\documentclass[pdflatex,sn-nature]{sn-jnl}% Style for submissions to Nature Portfolio journals
\newcommand{\cz}[1]{\textcolor{blue}{C.Z.:#1}}

\graphicspath{{./}{figure/}}
\usepackage{soul}
\usepackage{xcolor}
\usepackage{ulem}
\usepackage{threeparttable}

\usepackage{graphicx}%
\usepackage{multirow}%
\usepackage{amsmath,amssymb,amsfonts}%
\usepackage{amsthm}%
\usepackage[title]{appendix}%
\usepackage{xcolor}%
\usepackage{textcomp}%
\usepackage{manyfoot}%
\usepackage{booktabs}%
\usepackage{algorithm}%
\usepackage{algorithmicx}%
\usepackage{algpseudocode}%
\usepackage{listings}%
\setcitestyle{super,open={},close={}}
\theoremstyle{thmstyleone}%
\theoremstyle{thmstyletwo}%

\theoremstyle{thmstylethree}%

\begin{document}

\title[Article Title]{%Resolving small-scale structure tightens 21-cm forest limits on the intergalactic medium
%\ydx{The temperature of the Universe at reionization constrained by the dark forest (TBD)}
The temperature of neutral patches in the Universe at reionization constrained by the dark 21-cm forest 
%\ydx{on the cosmic dawn}\mz{but we are far away from cosmic dawn}
}


\author[1,2]{\fnm{Chen} \sur{Zhang}}\email{chenzhang@bao.ac.cn}

\author*[1]{\fnm{Meng} \sur{Zhou}}\email{zhoumeng@bao.ac.cn}

\author*[1]{\fnm{Bin} \sur{Yue}}\email{yuebin@nao.cas.cn}

\author*[1]{\fnm{Yidong} \sur{Xu}}\email{xuyd@nao.cas.cn}

\author[1,3]{\fnm{Wenkai} \sur{Hu}}\email{wkhu@nao.cas.cn}

\author[1,2]{\fnm{Xuelei} \sur{Chen}}\email{xuelei@cosmology.bao.ac.cn}

\affil[1]{\orgdiv{State Key Laboratory of Radio Astronomy and Technology}, \orgname{National Astronomical Observatories, CAS}, \orgaddress{\street{20A Datun Road}, \city{Chaoyang District}, \postcode{100101}, \state{Beijing}, \country{People's Republic of China}}}

\affil[2]{\orgdiv{School of Astronomy and Space Science}, \orgname{University of Chinese Academy of Sciences}, \orgaddress{\postcode{10049}, \state{Beijing}, \country{People's Republic of China}}}

\affil[3]{\orgdiv{Department of Physics \& Astronomy}, \orgname{University of the Western Cape}, \orgaddress{\street{Robert Sobukwe Road}, \city{Cape Town}, \postcode{7535}, \country{South Africa}}}


\abstract{
%\sout{The 21-cm forest, produced by neutral hydrogen absorption against distant radio sources, probes the thermal state of gas near the end of reionization.}
During the epoch of reionization, the gas in ionized regions is photo-ionized and heated to above $10^4$ K, while the temperature of neutral patches remains poorly constrained.
The 21-cm forest, the absorption lines produced by neutral hydrogen against distant radio sources, %. In recent years, it has attracted increasing attention 
has emerged as a powerful probe for the thermal state of gas before the end of reionization.
%\sout{Interpreting its non-detection requires understanding how small-scale structure and different heating processes affect the absorbing gas. Here we use high-resolution hydrodynamical simulations around redshift 5.6 to model the forest and its one-dimensional power spectrum. Without X-ray heating, cold, moderately overdense gas dominates the absorption. Gravitational collapse and shocks preferentially heat denser gas, whereas X-rays heat the remaining cold gas and suppress its absorption. }
Interpreting this signal requires thoroughly understanding of how the smallest structures and various heating processes affect the absorbing gas. Here we use high-resolution hydrodynamical simulations to investigate this problem. %
Shocks induced by gravitational collapse preferentially heat denser gas. As a consequence, cold, mildly overdense gas dominates the absorption in the absence of X-ray heating. However, X-rays from early galaxies heat such cold gas and suppress its absorption.
%\sout{Assuming zero forest signal and Gaussian noise at the sensitivity of current observations with the upgraded Giant Metrewave Radio Telescope, we constrain the mean temperature of the neutral gas.}
Based on the non-detection of 21-cm forest toward a source at $z=5.84$ in the latest analysis with data from %observation carried out by 
the upgraded Giant Metrewave Radio Telescope, we obtain constraints on the mean temperature of the neutral gas along this specific line of sight.
In the case with a mean neutral hydrogen fraction of 0.1, temperatures below 46.2~K are strongly disfavored by the null detection at 95\% level, which is the tightest constraint so far. 
Within our model framework, this limit disfavors shock heating alone, highlighting the requirement of additional heating of the neutral gas, probably from X-rays produced by early galaxies.
%pointing to additional heating of the absorbing gas.
%\mz{TBD.}\mz{Plz confirm the author list.}
%\BY{Here do we need to emphasize that this is the tightest (or lowest temperature) constraint so far we know?}
%\cz{I check the results relevant to our work so far(including Dhandha2025-joint constraints including HREA results, Soltinsky2026-forest, Kongprachaya2026-forest) and don't find any result giving a stronger limit than ours. However, Considering that they use different models and we don't use the real data from uGMRT, should we have further discussions about it?}
}




\maketitle

\section{Introduction}\label{intro}
%with respect to the thermal state 
%1 brief intro of 21cm forest
%\mz{Shall update the intro and the entire paper, see discussion }
During the epoch of reionization (EoR), the earliest galaxies heated the intergalactic medium (IGM) by at least a factor of $\sim$100.  
The IGM's thermal history encodes unique information on the formation and properties of those first galaxies, yet the timing, magnitude, and physical origin of this heating remain poorly constrained.
%\ydx{The intergalactic medium (IGM) was heated by at least two orders of magnitude by the earliest galaxies during the epoch of reionization (EoR), and the heating history of the early Universe encodes critical information on the formation and properties of the first galaxies which drove the reionization process.}
%\hl{Owing in part to the faintness of early galaxies, }EoR remains one of the least observationally constrained phases of cosmic history. %mz: I remove this since we already mention EoR is poorly constrained
The 21-cm line of neutral hydrogen is the most promising tracer of this era, but its sky-averaged spectrum or maps of its fluctuations
%from Rennan Barkana
%\ydx{need to use less technical words} 
are severely contaminated by bright astrophysical foregrounds and instrumental effects\cite{Furlanetto:2006jb}. %\mz{Yes, it is. But here I only raise the problem wrt foreground because I want to relate it to the next sentence. I am not sure we can say the 21-cm forest can also alleviate the problem of instrumental effect}%done 
The 21-cm forest, in analogy to the Lyman-$\alpha$ forest, can largely alleviate this problem\cite{Carilli:2002ky}, because its narrow absorption feature of intervening neutral gas sits against spatially compact and spectrally smooth radio sources that can outshine the diffuse foregrounds.
%\WH{Maybe add explanation about the advantage in terms of narrow absorption features against a smooth source continuum. Source brightness alone does not make sure the forest signal is immunity to foregrounds or calibration artifacts.} \ydx{need to explain a bit.} %tbc 
Beyond its robustness to foreground contamination, the forest is also sensitive to small-scale structures along individual lines of sight that can potentially be resolved by the fine frequency resolution of radio telescopes\cite{Carilli:2002ky,Furlanetto:2006dt,Xu:2009dr}.

%2 brief review of null detection work by Soltinsky and Kongprachaya
Owing to upgrades to radio telescopes (e.g., uGMRT\cite{Gupta:2017}, LOFAR\cite{Haarlem:2013} and MWA\cite{Tingay:2013}), and the discovery of high-redshift radio sources, the prospects of detecting the 21-cm forest have improved significantly. 
Forecasts indicate that although a statistical detection requires deeper observations with current or future experiments\cite{Soltinsky:2024mzy,Cang:2026jgs} (e.g., SKA-Low\cite{Dewdney:2009}), a null detection can still yield useful constraints on the IGM\cite{Soltinsky:2024mzy}. 
Motivated by this insight, two independent analyses of archival uGMRT observations of the radio-loud quasar PSO J352.4034--15.3373 (hereafter J352--15) have recently been reported\cite{Soltinsky:2026yor,Kongprachaya:2026evs}. %
Both analyses found no evidence for 21-cm absorption, yet both disfavor cold and substantially neutral gas at z $\sim$ 5.6. %
However, this null detection is particularly informative because the optical spectroscopy of J352--15 suggested a tentative absorption feature~\cite{2018ApJ...861L..14B,2025ApJ...985...34R}, indicating substantial neutral hydrogen along this line of sight. % 
This neutral hydrogen gas, if indeed it is present, must therefore be sufficiently heated to suppress the 21-cm absorption, turning this null detection into constraints on the IGM thermal state.

%3 brief review about impact of small scale structure
These constraints arise from inference that compares observed data with forward models of the 21-cm forest, whose reliability determines the robustness of the inference. 
Several studies have shown that small-scale structures are the primary contributors to deep 21-cm absorption lines. 
Semi-analytic models predict that strong 21-cm absorption features can be associated with $\sim 10^5$--$10^6\,M_\odot$ minihalos \cite{Furlanetto:2002ng,Xu:2010us,Naruse:2026oxg}. 
Hydrodynamic simulations find that filaments also contribute substantially\cite{Semelin:2015wca}, and subhalos can enhance the optical depth of their host halos by up to an order of magnitude\cite{Kadota:2023kch}. 
Moreover, the 21-cm forest is uniquely sensitive to these small scales, probing cosmological fluctuations at $k > 10\, {\rm Mpc}^{-1}$ that are inaccessible to other EoR probes\cite{Shimabukuro:2014sd}. 
However, existing forward models for inference have not yet fully captured these small scales where non-linear hydrodynamics dominate the density and temperature evolution. 

%4 brief intro what we have done and what we have found in this paper
In this article, we forward-model the 21-cm forest signal including the contribution of small-scale structures, using a set of high-resolution hydrodynamical simulations run by a modified version of GADGET-4\cite{Springel:2020plp}. %
We find that once small-scale structures are resolved, gas outside halos also accounts for a large fraction of the 21-cm optical depth, resulting in a stronger forest signal at the same IGM temperature than low-resolution simulations. %models 
%and analytical treatments. 
%\ydx{(Are you sure the signal is stronger than in analytical treatments?)} 
%\mz{That is a good question...not sure actually, we can just say stronger than low-resolution simulations.}
By varying shock heating strength and X-ray background emissivity, we construct 26  simulations %models
spanning a broad range of thermal and ionization histories of the IGM. %
Then a Bayesian inference is performed on the uGMRT null-detection using mock forest power spectra from these simulations, %models, 
which consequently yields a lower limit of gas temperature of $46.2$\,K at 95\% level in a neutral patch at $z\simeq5.6$, potentially more informative than previously thought. %
This new bound is among the tightest constraints obtained so far on the temperature of the IGM at $z\simeq5.6$, from the 21-cm forest observation and other probes.
%\mz{This statement shall be confirmed after we finish the discussion section}
%\ydx{for the same IGM temperature}. %
%Consequently, our inference yields stronger constraints from the same null detection, raising the minimum allowed gas temperature by a factor of several compared with Ref.~\cite{Soltinsky:2026yor}.
%\hl{consequently yields a higher minimum allowed gas temperature of xxxx, which xxxx by a factor of several compared with Ref.}~\cite{Soltinsky:2026yor}\hl{, potentially more informative than previously thought.}
%\ydx{Consequently, the null detection from the uGMRT yields XXX... , potentially more informative than previously thought.}

%shall turn to second sub-paragraph about some details
%Capturing these structures requires hydrodynamical simulations that resolve them directly. 
%We use a modified version of the GADGET-4\cite{Springel:2020plp} to generate high-resolution simulations. 
%With $2\times512^3$ particles in a box with a comoving size of $1.1\,h^{-1}{\rm cMpc}$, the simulations resolve halos down to $\sim10^5 M_\odot$ together with the cosmic structures connecting them. 
 
%\mz{Combine the last two para}
%\mz{Emphasize the temperature limit on a neutral region}
%%%%%%%%%%%%%%%%%%%%%%%%%%%%%%%%%%%%%%%%%%%%%%%%%%%%%%%%%%%%
%%%%%%%%%%%%%%%%%%%%%%%%%%%%%%%%%%%%%%%%%%%%%%%%%%%%%%%%%%%%%%%%%%%%%%%

\section{Results}
\label{results}
%\cz{I've cheched it.}
%mz:1 how we simulate 21cm forest spectrum,
The 21-cm forest originates from neutral regions during the EoR.
Its absorption signal depends on the density, neutral fraction, and spin temperature $T_{\rm S}$ of hydrogen gas along the line of sight. 
We use a modified version of the GADGET-4 code\cite{Springel:2020plp} to simulate the positions, velocities, and thermal energy of gas particles in a neutral patch of the IGM at $z\simeq5.4$--$5.8$, corresponding to observed frequencies of $209.0$--$222.5$\,MHz for the 21-cm line, as observed for J352-15. 
With $2\times512^3$ particles in a comoving box of $(1.1\,h^{-1}\,{\rm cMpc})^3$, the simulations resolve halos down to $\sim10^5 M_\odot$ together with other structures connecting them. %
Structures captured at finer resolutions are verified to have negligible contributions to the 21-cm forest signal (see Methods).
We modify its particle evolution to include heating and ionization by an {\it external} X-ray background, in addition to the native treatments of shock heating, Compton heating/cooling, and collisional ionization. % 
%(regulated by an artificial-viscosity parameter $\alpha$ \ydx{TBD}\mz{need a brief explanation about alpha}), 
The strength of shock heating is regulated by the artificial-viscosity parameter $\alpha$ (see Methods). $\alpha$ parametrizes the strength of the viscosity force that dissipates the kinetic energy of shocks into the thermal energy of gas, whose typical value %suggested by GADGET-4 
is lower than 1\cite{Springel:2020plp}. %
We thus bracket $\alpha$ between 0 and 1, with $\alpha=0$ completely turning off the shock heating and $\alpha=1$ producing the strongest shock heating. %
%\BY{AI said $\alpha$ can be larger than one, however, it does not necessarily mean the shock-heating becomes larger accordingly. Probably here we say $\alpha=1$ producing the fiducial amplitude shock-heating set in GADGET-4?}
%\mz{GADGET-4 code paper suggests alpha $\sim$ (0.5, 1), ``with typical values in the range ( 0.5-1.0)'', as I cite here. Therefore I prefer ``typical value suggested by GADGET-4 is lower than 1''.}
We model the X-ray emissivity to be proportional to the rate of the collapse fraction\cite{Xu:2010us}, parameterized by an X-ray efficiency parameter $f_{\rm X}$. 
%\hl{X-ray ionization and heating rates are incorporated with a pre-generated lookup table, interpolated across redshift.}\mz{Here I explicitly express we use a lookup table but I am not sure if it is really necessary since it is way too technical.}
$T_{\rm S}$ is assumed to be fully coupled to $T_{\rm K}$ since the early Ly$\alpha$ background is expected to saturate the Wouthuysen--Field effect\cite{Wouthuysen:1952,Field:1958} during the late EoR as appropriate for the present analysis.
%\mz{explicitly express we use an external table}%mz is it really necessary...
%\mz{say alpha=0, and alpha=1 is fiducial}

\begin{figure}[h!]
    \centering
% Independent panels inserted at native size; positions and spacing only.
\begingroup
\setlength{\unitlength}{1mm}
\begin{picture}(125,86.225523)
\put(4.576728,0.300000){%
\includegraphics{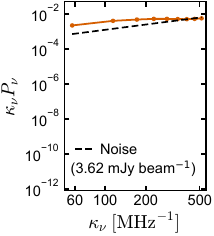}%
}%
\put(41.660061,0.300000){%
\includegraphics{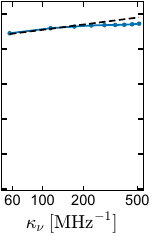}%
}%
\put(68.160061,0.300000){%
\includegraphics{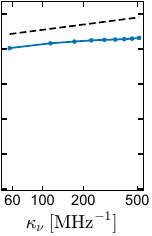}%
}%
\put(94.660061,0.300000){%
\includegraphics{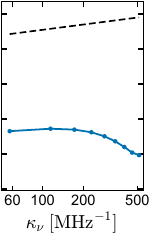}%
}%
\put(7.376902,42.598873){%
\includegraphics{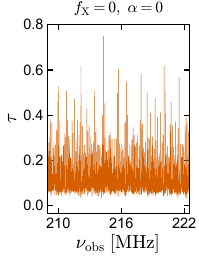}%
}%
\put(41.383541,42.598873){%
\includegraphics{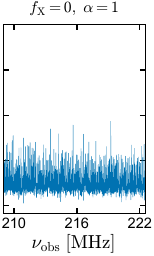}%
}%
\put(67.883541,42.598873){%
\includegraphics{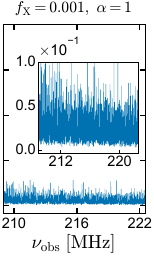}%
}%
\put(94.383541,42.598873){%
\includegraphics{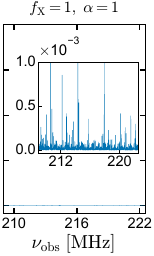}%
}%
\end{picture}
\endgroup
\caption{\textbf{21-cm forest spectra and 1D power spectra for four representative IGM models.}
\textbf{Top,} optical depth $\tau$ as a function of observed frequency $\nu_{\rm obs}$ along a common sightline through each model.
\textbf{Bottom,} dimensionless one-dimensional power spectra $\kappa_\nu P_\nu$ averaged over 4,000 sightlines in the redshift interval centered at $z\simeq5.60$.
Columns correspond to the four models, labeled by the X-ray efficiency $f_{\rm X}$ and artificial-viscosity coefficient $\alpha$.
Colored curves show the model predictions; black dashed curves mark the white-noise level corresponding to $\sigma_N=3.62\,\mathrm{mJy\,beam^{-1}}$ per channel estimated from the uGMRT observations\cite{Soltinsky:2026yor}.
%\ydx{(Use only two colors: one for $\alpha = 0$ and the other for $\alpha = 1$. Correct the legend: 3.62 mJy beam$^{-1}$. The left cut-off in lower panels correspond to the box size?)}
%\cz{I've fixed this problem, and The left cut-off in lower panels do correspond to the $1.1\mathrm{cMpc/h}$ box size.}
%\BY{If we only list $\alpha=0$ and $\alpha=1$, shall we label it more straightforwardly as ``no shock-heating'' and ``with shock-heating''?}
%\cz{1. We use several intermediate values of $\alpha$ between 0 and 1 in our inference. While "without shocks" corresponds only to $\alpha=0$, "with shocks" could refer to any model with $\alpha>0$, including those with intermediate values($0<\alpha<1$). Since we only show the $\alpha=1$ model here, simply labeling it as "with shocks" could be misleading. 2. Another practical reason is that there simply isn't enough space in the figure for longer labels. maybe it's not a problem? further discussion......}
}
    \label{fig:tau_1Dps}
\end{figure}

%mz:2 show 21cm forest signal (upper panel, fig 1) with various parameter set, describe the figure and say some message
%From these simulations, we compute the 21-cm optical depth $\tau$ in models with different IGM thermal and ionization histories.
Varying $\alpha$ and $f_{\rm X}$, we run simulations with different IGM thermal and ionization histories and compute the 21-cm optical depth $\tau$ in a channel width of $6.1$\,kHz, in accordance with the observed data for J352-15.
%mz : after a second thought, 
%driven by shock heating and X-ray heating
%\footnote{\hl{We do not include the post-processing of large ionized bubbles here.}\mz{I am not sure we should mention the post-processing here, which might be confusing}}.
%\ydx{To be revised: these models are incorporated in the simulations rather than post-processed. And make it clearer the two heating mechanisms.}
The upper panels of Fig.~\ref{fig:tau_1Dps} show the value of $\tau$ along one fixed sightline in four representative models with increasing heating strength from left to right.
Without shock or X-ray heating, the 21-cm optical depth exhibits deep absorption features. 
Both heating mechanisms markedly weaken the absorption but in different ways. 
Shock heating reduces the strongest absorption features but leaves the minimum optical depth essentially unchanged. 
In contrast, X-ray heating suppresses the absorption across the full range of optical depths.
This is because shock dissipation heats only the dense, shocked gas, while X-ray photons, with long mean free paths, heat the diffuse IGM approximately uniformly in our simulation box.

%mz:3 show 1D power spectrum (lower panel, fig 1), describe the figure and say some message
Next, we compute the dimensionless one-dimensional (1D) power spectrum $\kappa_\nu P_\nu$ of the normalized 21-cm forest transmission from 4,000 sightlines across the redshift range from 5.4 to 5.8
%ten redshift intervals 
%\ydx{(Can we just say across a redshift interval from XX to XX?)}\mz{I see your point. The word ``interval'' has another meaning in the current data processing; we can say across the redshift range/extent from xx to xx} 
(see Methods), where $\kappa_\nu=2\pi\eta$ is the angular %\ydx{(angular??)} \mz{yes, ``angular Fourier conjugate of frequency'' quote from Soltinsky. It is not the ``angular'' in the ``angular direction'', but wrt the 2pi here. The non-angular conjugate should be eta.}
wavenumber conjugate to frequency, with $\eta$ being the Fourier-delay variable. %\ydx{(need to explain $\kappa_\nu$)} 
We plot $\kappa_\nu P_\nu$ in the redshift interval centered at $z\simeq5.60$ in the lower panels of Fig.~\ref{fig:tau_1Dps}.
The amplitude of $\kappa_\nu P_\nu$ tracks the depth of the absorption features in the upper panels, decreasing with increasing heating strength. 
In addition, the model with the strongest X-ray heating ($f_{\rm X}=1$) exhibits a downturn at large $\kappa_\nu$ due to thermal broadening, consistent with Ref.~\cite{Soltinsky:2024mzy}.
At very high gas temperatures, the absorption features are thermally broadened in velocity space, damping power at the smallest scales, similar to the thermal cutoff in 1D Ly$\alpha$ forest power spectrum\cite{2010MNRAS.404.1281P}.
%\cz{Strong X-ray heating does suppress the power at all k modes, but the downturn in shape comes from thermal broadening, not from X-rays smoothing out small-scale temperature fluctuations. I will show detailed infromation and pictures in WeChat group.}
We also plot the 1D noise spectrum of the archival uGMRT observations ($\sigma=3.62\,\mathrm{mJy\,beam^{-1}}$ per frequency channel\cite{Soltinsky:2026yor}) with black dashed curves. 
Among the four cases, only the model without any heating rises significantly above the noise level,  which is clearly excluded by %consistent with 
the reported null detections\cite{Soltinsky:2026yor,Kongprachaya:2026evs}. %
The strongest-shock case ($\alpha=1$) lies just at the noise level. 
The null detection therefore disfavors shock heating alone, and hints at the presence of an additional heating component within the framework of our model. 
%\ydx{(Does the large-scale part of the 2nd case lie a little bit higher than the noise level? That's why we could indicate some additional heating?)}\mz{Honestly speaking, it is hard to tell. The curve just lies on the noise level; you may say ``weakly disfavor shock heating alone''. My very first statement here is just that we need some heating, but not some heating beyond shock heating. But from the inference later, it requires a temperature over 39K, which is beyond (fx=0, alpha=1), indicating there is heating beyond shock. For consistency, we strengthen the statement here. }
%\BY{Here the signal without any heating is well above the noise, it means that the non-detection must imply that there must exist somewhat heating, and the 21 cm signal do have the ability to constrain the IGM thermal status.}

\begin{figure}[h!]
    \centering
% Independent panels inserted at native size; positions and spacing only.
\begingroup
\setlength{\unitlength}{1mm}
\begin{picture}(125,45.194446)
\put(1.562500,0.300000){%
\includegraphics{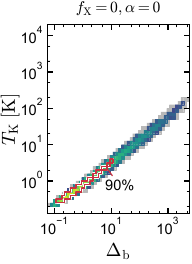}%
}%
\put(34.033414,0.300000){%
\includegraphics{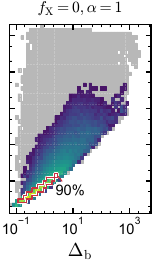}%
}%
\put(60.033414,0.300000){%
\includegraphics{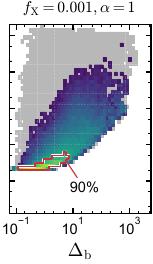}%
}%
\put(86.033414,0.300000){%
\includegraphics{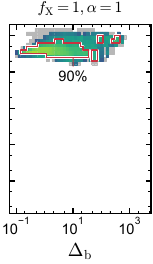}%
}%
\put(112.723611,8.413889){%
\includegraphics{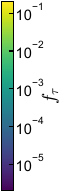}%
}%
\end{picture}
\endgroup
    \caption{\textbf{Temperature--density distribution of the gas contributing to 21-cm absorption.}
The panels show the four models corresponding to the columns in Fig.~\ref{fig:tau_1Dps} at $z=5.6$.
The axes are baryon overdensity, $\Delta_{\rm b}=\rho_{\rm b}/\bar\rho_{\rm b}$, and kinetic temperature, $T_{\rm K}$, where $\bar\rho_{\rm b}$ is the cosmic mean baryon density.
Color shows each bin's contribution $f_\tau$ to the optical depth, averaged over 100 sightlines and normalized to the total separately for each model.
Red boundaries enclose the bins with the largest contributions that together account for $90\%$ of this total.
Grey bins together contribute less than $0.05\%$ of the total.}
    \label{fig:tau_scatter}
\end{figure}

\begin{figure}[h!]
    \centering
% Independent panels inserted at native size; positions and spacing only.
\includegraphics{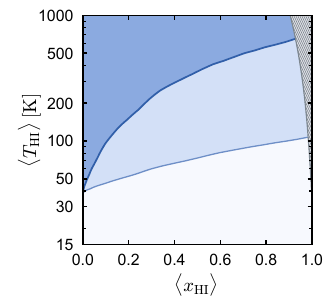}%
\hspace{0.8mm}%
\includegraphics{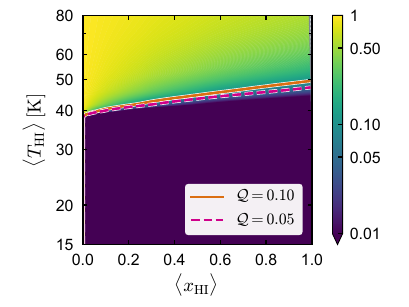}
    \caption{\textbf{Constraints on the neutral intergalactic medium from a null detection of the 21-cm forest 1D power spectrum targeting J352–15.}
The parameters are the volume-averaged neutral fraction $\langle x_{\rm HI}\rangle$ and volume-averaged neutral-gas kinetic temperature $\langle T_{\rm HI}\rangle$, evaluated at $z=5.6$.
\textbf{Left,} joint $68\%$ and $95\%$ posterior credible regions, shown in dark blue and light blue, respectively.
The joint prior is uniform in $\langle x_{\rm HI}\rangle$ and $\log_{10}(\langle T_{\rm HI}\rangle/\mathrm K)$ within the bounds given in Methods.
\textbf{Right,} the likelihood ratio $\mathcal{Q}=\mathcal L/\mathcal L_{\rm noise}$. 
Orange solid and magenta dashed contours mark $\mathcal{Q}=0.10$ and $0.05$, respectively.
Regions with $\mathcal{Q}\le0.05$ are strongly disfavored.
Grey hatched regions lie outside the allowed prior range.}
%The left and right panels display $15$--$500\,\mathrm K$ and$15$--$100\,\mathrm K$, respectively; the credible regions use the full $15$--$10^4\,\mathrm K$ prior range.}
    \label{fig:inference}
\end{figure}

%mz:4 comment possible and noticable effect on 21cm forest signal/1D power spectrum due to small scale structure/hydro sim/shock heat
%mz:6 the scatter plot with respect to density and temperature (you can skip this paragragh before you have the plot) 

%para5:Continuing from the fig1, we show the gas distribution of 21-cm forest in FIG.2(say we select T_K, Delta_b to show it),and say what states of gas are the primary contributors to 21-cm absorption, ref mz:6
To further understand how each heating mechanism suppresses the 21-cm forest signal and which gas produces the absorption, we examine the contributions from gas at different densities and temperatures across our models.
We compute the contribution of individual gas particles to the optical depth accumulated over $209.0$--$222.5$\,MHz ($z\simeq5.4$--$5.8$), and bin the particles by their baryon overdensity $\Delta_{\rm b}$ and kinetic temperature $T_{\rm K}$. 
In each $(\Delta_{\rm b},T_{\rm K})$ bin, we estimate the fraction $f_\tau$ of the total accumulated optical depth, normalized to unity for each model
(see Methods).
%\BY{We need to give the definition of $f_\tau$ more clearly.}
%\cz{I add some explanations at the end of Section 4.1.}
In Fig.~\ref{fig:tau_scatter}, we plot $f_{\tau}$ averaged over 100 sightlines for each model.
The red contours enclose the bins that together account for 90\% of the total optical depth, while the parameter space marked in grey together contributes less than 0.05\%.

For the unheated model (leftmost panel of Fig.~\ref{fig:tau_scatter}), the absorption is dominated by cold, mildly overdense gas with $\Delta_{\rm b} \lesssim 10$, which is likely to be filaments, sheets, or ambient gas surrounding halos, 
%\ydx{(or ambient gas surrounding halos, but not necessarily filaments or sheets?)}\mz{Not sure. Our point here is that the mildly overdense gas is dominant. We do not care whether it is filaments, sheets, or just ambient gas}\cz{For the unheated model, The sheets even not filaments contribute most to the 21-cm forest power spectra, and gas surrounding haloscontributese little to the 21-cm forest PS because of its high temperature. However, when we talk about a heated model, gas surrounding halos contribute more to the 21-cm forest PS.}
rather than the densest regions where halos are expected to reside. 
These mildly overdense structures are precisely the small-scale features that low-resolution forward models smooth out. %
The densest gas contributes less because it is heated during gravitational collapse, 
%\ydx{(with $\alpha=0$, the gas is purely adiabatically heated?)}\mz{Roughly yes, if you neglect Compton heating/cooling} 
and its higher temperature suppresses its optical depth significantly.
%offsets its higher density. 
In addition, such regions occupy only a small fraction of the volume. We also notice that, as expected, the adiabatic relation is maintained for all particles.

In the second panel of Fig.~\ref{fig:tau_scatter}, we notice that  
%\ydx{(Seems not fully-true from the figure...)}
shocks break the adiabatic relation and produce a broad temperature scatter while leaving the lowest-density, diffuse IGM largely unaffected. 
Accordingly, the dominant contribution to the optical depth shifts towards lower overdensities. 
This is consistent with the behavior of $\tau$ in Fig.~\ref{fig:tau_1Dps}.
Shock heating suppresses the strongest absorption features but barely changes the minimum optical depth set by the diffuse IGM.

%para6:anaylse the main contribution part for different fX.
With X-ray heating included (right-hand panels of Fig.~\ref{fig:tau_scatter}), the gas distribution shifts to higher temperatures overall. 
The contribution from cold, diffuse gas declines steadily as $f_{\rm X}$ increases, while denser gas accounts for a growing fraction of the remaining optical depth.
This also matches Fig.~\ref{fig:tau_1Dps}, where X-ray heating suppresses the absorption uniformly across the full range of optical depths, including the floor set by the diffuse IGM.

%%%%%%%%%%%%%%%%%%%%%%%FIG 3:Constraints on heating/ionization from non-detection results%%%%%%%%%%%%%%%%%%%%%%
%mz:7 show the inference plot (left panel fig 3), inference based on Bayesian factor, briefly describe what we have done and what we have found

Our simulations demonstrate that shock and X-ray heating suppress the 21-cm forest through distinct mechanisms and to markedly different degrees. 
We now use these forward models together with the observed null detection to place quantitative constraints on the state of the IGM. 
Specifically, we compute mock 21-cm forest power spectra over $209.0$--$222.5$\,MHz from 26 simulated models.
%\ydx{(how do these models cover the parameter space?)}
Six of them sample $\alpha\in\{0,\,0.1,\,0.25,\,0.5,\,0.75,\,1\}$ with $f_{\rm X}=0$. The remaining eighteen sample $f_{\rm X}$ approximately log-uniformly in $f_{\rm X}$ between $10^{-4}$ and $6$ with $\alpha=1$ (see Methods and Extended Data Table~\ref{tab:inference_model_grid}) and compare them with the uGMRT null detection\cite{Soltinsky:2026yor,Kongprachaya:2026evs} with $57.2\,\mathrm{MHz}^{-1}\le\kappa_\nu\le514.7\,\mathrm{MHz}^{-1}$.
Since no forest signal is detected, the noise-subtracted 1D power spectrum is consistent with zero. 
Therefore, we compare each model with this null measurement through a Gaussian likelihood whose covariance matrix includes both noise and sample variance (see Methods). 
We also include the impact of ionized bubbles larger than the simulation boxes in post-processing (see Methods). 
Incorporating this impact reduces the predicted power and increases the variance without changing the simulated gas temperature. 
The inference is performed in terms of the volume-averaged neutral fraction $\langle x_{\rm HI}\rangle$\footnote{$\langle x_{\rm HI}\rangle$ should be regarded as the global average over the whole Universe, including the contribution from X-ray ionization inside the box and ionized bubbles larger than the box. The 21-cm forest signal, however, originates
from the neutral patches that are not yet ionized.} and the volume-averaged temperature $\langle T_{\rm HI}\rangle$ so that our results can be directly interpreted with respect to the physical state of the IGM.

%\ydx{Does $\langle x_{\rm HI}\rangle$ include the X-ray ionization? Or just equivalently the probability of the simulation box being located in a neutral region? Details to be given in Methods, but we have to explain here physically, to make the story logically complete.}\mz{see footnote below}
%\BY{Probablly we need to clarify here what is $\langle x_{\rm HI}\rangle$, it is the volume-averaged neutral fraction of our simulated box, or of the full Universe? }

We first present the constraints based on the Bayesian posterior credible regions. 
We adopt a joint prior uniform in $\langle x_{\rm HI}\rangle$ and in $\log_{10}(\langle T_{\rm HI}\rangle/\mathrm{K})$, roughly over $0\le\langle x_{\rm HI}\rangle\le1$ and $15\,\mathrm{K}\le\langle T_{\rm HI}\rangle\le10^{4}\,\mathrm{K}$ (see Methods), consistent with the prior adopted in Ref.~\cite{Soltinsky:2026yor}. 
The left panel of Fig.~\ref{fig:inference} shows the resulting 68\% and 95\% joint posterior credible regions in this parameter plane. 
At $\langle x_{\mathrm{HI}}\rangle=0.1$, the lower edge of the 68\% credible region is $\langle T_{\mathrm{HI}}\rangle=96.5\,\mathrm{K}$, and at $\langle x_{\mathrm{HI}}\rangle=0.9$ it is $\langle T_{\mathrm{HI}}\rangle=627.1\,\mathrm{K}$. % 
The corresponding 95\% bounds are $46.2\,\mathrm{K}$ and $100.7\,\mathrm{K}$, respectively. 
In general, the posterior also disfavors cold, substantially neutral gas at $z\le5.80$ and places stronger temperature constraints than previous analyses\cite{Soltinsky:2026yor,Kongprachaya:2026evs}. 
Note that at lower $\langle x_{\rm HI}\rangle$ the constraints become loose, because the 21-cm forest signal then occupies only a small fraction of the full spectrum. 
The sample variance is correspondingly larger. 
$\langle x_{\rm HI}\rangle$ near the end of reionization ($z\simeq5.6$) should be quite low since most of the Universe is already ionized and the 21-cm forest is observable only within the remaining neutral patches. 
Our reported constraints at $\langle x_{\rm HI}\rangle=0.1$ represent a benchmark scenario that is consistent with reionization, while the constraints at $\langle x_{\rm HI}\rangle=0.9$ should be regarded as a conservative case for a predominantly neutral Universe. 
%\mz{need another comment that lower xHI is more consistent with the end of EoR}
%\BY{I guess it is this}
%\mz{I agree, I will add some comment above, where we first introduce $\langle x_{\rm HI}\rangle$.}

Our tighter constraints arise because our high-resolution hydrodynamical forward models capture small-scale mildly overdense structures that are absent in previous low-resolution simulations\cite{Soltinsky:2026yor,Kongprachaya:2026evs}.
%\mz{need a convergence test wrt resolution, i.e., structure, perhaps not here, the statement is made in the very beginning} 
%\ydx{\sout{and analytical treatments}\cite{Xu:2009dr,Xu:2010us}}. \WH{Just a question: is it possible that the stronger limits could also partly arise from the methodological differences?}\mz{If you are referring to the differences in forward modeling, then I would rather say it is our selling point instead of caveats. If you are referring to the inference approach, we use a very similar (almost the same) inference method for the estimation of the posterior credible region.}
As shown in Fig.~\ref{fig:tau_scatter}, most of the 21-cm optical depth arises from these structures, which occupy a large volume fraction in the simulation box. 
%most of the 21-cm optical depth arises from moderately overdense gas, which occupies a large volume fraction and is distributed on small scales \ydx{(this is hard to understand)}.\mz{how about ``''? bingo}
%\ydx{(We need a statement of convergency of our simulation somewhere, maybe here, with details of tests given in Methods.)}\mz{with respect to the number of models? resolutions? number of sightlines?}
%\ydx{(Mainly with respect to resolutions here. The others to be discussed in Methods.)}
%\mz{we have a statement wrt sightlines in Methods. I do not think we can offer the details to support the convergence statement wrt to resolutions and the number of models.}
Resolving these structures yields a stronger forest signal at fixed average IGM properties. 
As a result, a null detection requires a higher average temperature to suppress the power below the noise level, yielding tighter lower bounds on $\langle T_{\mathrm{HI}}\rangle$.

%mz:8 show the inference plot (right panel fig 3), inference based on posterior likelihood, briefly describe what we have done and what we have found
However, the null detection only provides a lower bound on $\langle T_{\rm HI}\rangle$.
Above this lower bound, the predicted forest power spectrum already lies below the noise level, resulting in an essentially flat likelihood\cite{Gariazzo:2019xhx}.
The posterior is therefore sensitive to the adopted prior range. 
Raising the upper end of the temperature prior, for instance, would shift the reported bounds to higher temperatures.

%para8: show/analyse our bayesian factor results, and comment the difference ,ref mz:7,8
To avoid this prior dependence, we report an additional lower bound based on a 
%\mz{if we decide this is our key conclusion, we shall use another word than additional} 
prior-independent metric, the likelihood ratio $\mathcal{Q}=\mathcal{L} / \mathcal{L}_{\rm noise}$ (see Methods), where $\mathcal{L}_{\rm noise}$ is the likelihood of the noise-only case.
As shown in the right panel of Fig.~\ref{fig:inference}, the $\mathcal{Q}=0.05$ contour, where a model is twenty times less likely than the noise-only case, gives lower temperature limits of $\langle T_{\rm HI}\rangle\gtrsim39.9\,{\rm K}$ at $\langle x_{\rm HI}\rangle=0.1$ and $\langle T_{\rm HI}\rangle\gtrsim46.5\,{\rm K}$ at $\langle x_{\rm HI}\rangle=0.9$.
These limits are comparable to, though somewhat weaker than, the 95\% credible bounds derived above, but they do not depend on the adopted prior range.
We therefore suggest that future null-detection analyses of the 21-cm forest report a prior-independent metric of this kind alongside posterior credible intervals.

\section{Discussion}\label{discussion}
%mz: shall give a brief summary here
%\ydx{(I think we'd better emphasize on the thermal state of the IGM at the transition point of cosmic reionization, as that's the important question of broad interest. The high-resolution simulation is still a tool. Make our physical conclusions clearer: what's the temperature limit, the IGM must be heated in addition to the shock heating. Then discuss what we found during the investigation: the main contributors to the 21-cm absorption, the resolution requirement, and that's why we got tighter constraints, and here we can compare with previous results with low-resolution simulation.Finally, discuss the constraining power as compared with other 21-cm probes, constraints from HERA, and from SARAS2, to show that 21-cm forest is promising.)}
%\mz{clarify our statement is more solid on a neutral region and one sightline offer a limited constraint}

The thermal state of the IGM near the end of the EoR ($z\sim 6$) encodes the heating history of the early Universe and remains poorly constrained. %
The recent uGMRT null detection of the 21-cm forest towards J352--15 offers the first opportunity to constrain this regime. %
Applied to this null detection, our high-resolution forward models favor an additional heat injection beyond shock heating, most likely X-ray photons. % 
During our investigation, we find that mildly overdense gas---filaments, sheets and the ambient IGM---dominates the 21-cm optical depth within our framework. %
Resolving these small-scale structures yields a stronger forest signal at fixed average IGM properties than previous low-resolution simulations and analytical treatments. %
%\ydx{(Analytical treatments have issues with accuracy but not with resolution.)}\mz{done}

\begin{figure}[!h]
\centering
\includegraphics[width=120mm]{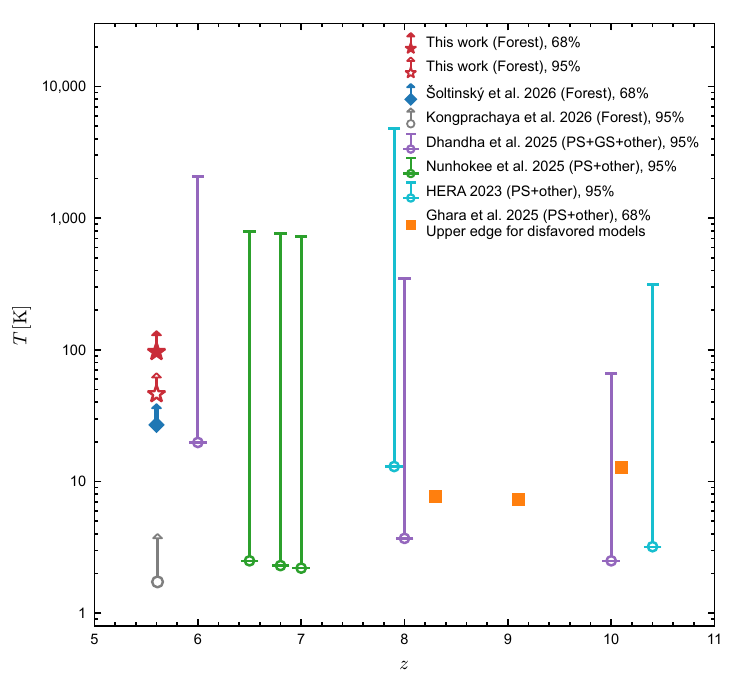}
\caption{\textbf{Constraints on the thermal state of neutral intergalactic gas.}
We plot the lower edges of our 68\% and 95\% joint credible regions at $z=5.6$ and $\langle x_{\rm HI}\rangle=0.1$ with the filled and open red stars, respectively.
%The filled and open red stars mark the lower edges of our 68\% and 95\% joint credible regions at $z=5.6$ and $\langle x_{\rm HI}\rangle=0.9$.
For reference, we also plot the 68\% lower limit from Ref.~\cite{Soltinsky:2026yor} (blue diamond) and 95\% lower limit from Ref.~\cite{Kongprachaya:2026evs} (grey circle),  both derived from the same uGMRT null detection. 
%The dark blue diamond marks the corresponding 68\% lower limit of $26.9\,\mathrm{K}$ from \v{S}oltinsk\'y et al.\cite{Soltinsky:2026yor}.
We also show recent observational constraints from other probes. 
Ref.\cite{Dhandha:2025dtn} (purple circle) combines the HERA 21-cm power spectrum upper limits, SARAS 3 global 21-cm signal null detection, UV luminosity functions (UVLFs), cosmic X-ray and radio background measurements (CXB and CRB). 
Ref.~\cite{Nunhokee:2025jbn} (green circle) includes the MWA 21-cm power spectrum upper limits, UVLFs, the CMB optical depth, and the neutral fraction inferred from the XQR-30+ Ly$\alpha$ forest analysis\cite{Qin:2024cna}.
%Bars span the two-sided 95\% credible intervals from Dhandha et al.\cite{Dhandha:2025dtn}, MWA\cite{Nunhokee:2025jbn} and HERA\cite{HERA:2022wmy}. An open circle is centred on the lower cap of each interval. 
%In the legend, Forest denotes 21-cm absorption, PS the interferometric 21-cm brightness-temperature power spectrum, GS the global 21-cm signal, and other non-21-cm constraints. 
Ref.~\cite{HERA:2022wmy} (cyan circle) includes the HERA 21-cm power spectrum upper limits, UVLFs, the CMB optical depth ($\tau_{\rm CMB}$), and dark-pixel statistics from quasar spectra\cite{McGreer:2014qwa}. 
Ref~\cite{Ghara:2025xzu} (orange square) includes the LOFAR 21-cm power spectrum upper limits\cite{Mertens:2025pvk} and $\tau_{\rm CMB}$.
%Dhandha et al.\cite{Dhandha:2025dtn} combine ultraviolet luminosity functions with X-ray and radio background measurements.
%For this work and \v{S}oltinsk\'y et al., temperatures are averaged over neutral gas, with $T_{\rm S}=T_{\rm K}$ assumed.
%The Kongprachaya et al. limit assumes a fully neutral island ($x_{\rm HI}=1$) at the mean density and does not fix the global neutral fraction. 
%We plot it at the midpoint of the searched range, $5.38<z<5.84$.
%Gold squares mark the upper endpoints of the 68\% temperature intervals for models disfavoured by the LOFAR power spectra\cite{Mertens:2025pvk}. 
%Ghara et al.\cite{Ghara:2025xzu} analysed each redshift separately, assuming a CMB-only radio background and using the Planck optical depth to constrain the ionized fraction.
%Colder models can also satisfy the LOFAR limits.
Note that the value of 95\% limit is not shown in Ref.~\cite{Soltinsky:2026yor}. %
Ref~\cite{Ghara:2025xzu} reports the upper endpoints of the 68\% temperature intervals for disfavored models. 
Temperatures denote $T_{\rm K}$, except for Ref.~\cite{Kongprachaya:2026evs,Nunhokee:2025jbn} that only report $T_{\rm S}$. %
Even so, they still provide valuable insights in the saturated coupling limit where $T_{\rm K}=T_{\rm S}$.
%Temperatures denote $T_{\rm S}$ for MWA and Kongprachaya et al.\cite{Kongprachaya:2026evs}, and $T_{\rm K}$ otherwise.
%The results depend on the adopted models and priors, and several analyses share observational data.
%\BY{There are two stars, one is filled and one is open, which one is our result? If it is the filled one, then it is very close to Soltinsky's result?}
%\cz{Both stars are our results for 68\% and 95\% respectively, and our 95\% result is close to Soltinsky's 68\% result.}
%\BY{This must be stated both in this caption and in the text. Moreover, I suggest to use larger symbol size for our results, compared to others.}
%\mz{@CZ. Plz use a larger symbol size}
}
\label{fig:temperature_constraints}
\end{figure}

%\mz{The same question, which one to be reported?}
Therefore, our forward models lead to a higher lower limit -- 46.2~K based on 95\% posterior credible regions -- on the temperature of neutral patches (Fig.~\ref{fig:inference}). %
%1 what do you mean by the thermal state of the IGM at the transition point of eor
%2 the second point is what I want to discuss. I am not sure this is our key statement is about shock heat or small-scale structure 
%3 most discussion about the our key results lie in the results section now.
%4 I agree with the discussion with other probes
%1 perhaps summarize the results focus on the thermal state at the end of reionization
%2 under fiducial shock heating model
%Our results show that high-resolution simulations of the 21-cm forest can capture the substantial contribution of small-scale structures, which places a tighter constraint on the thermal state of the IGM than low-resolution simulations or analytical treatments.
%\hl{The lower limits derived above exceed the temperatures that gravitational collapse and its associated shocks alone can produce in our simulations.} %
%These constraints are reported both as posterior credible regions and as a prior-independent likelihood ratio $\mathcal{Q}$ (Fig.~\ref{fig:inference}).
%Being applied to the uGMRT null detection, these models yield tighter lower limits on the thermal state of the IGM, reported both as posterior credible regions and as a prior-independent likelihood ratio $\mathcal{Q}$ (Fig.~\ref{fig:inference}).
%Within this framework, our inference for the uGMRT null-detection yields the \hl{highest lower-limit} 
%\ydx{(higher lower-limit?)}
%on the volume-averaged temperature of the neutral gas at the neutral fractions examined \hl{so far} (Fig.~\ref{fig:inference} and Fig.~\ref{fig:temperature_constraints}). 
In Fig.~\ref{fig:temperature_constraints}, we compare our results with those of Ref.~\cite{Soltinsky:2026yor,Kongprachaya:2026evs} and recent observational constraints\cite{HERA:2022wmy,Nunhokee:2025jbn,Dhandha:2025dtn,Ghara:2025xzu} on the IGM temperature from other probes, 
including the individual 21-cm power spectrum upper limits measured by HERA, MWA and LOFAR, the 21-cm global signal null detection reported by SARAS3, and other synergistic observations.
%a joint analysis of HERA power spectra, the SARAS3 global signal and other multiwavelength data extends these constraints to $z\gtrsim 6$.
%\BY{$\gtrsim6$?}
%The 21-cm forest at $z\simeq5.6$ provides a complementary probe of the neutral regions near the end of reionization. %
Our interpreted lower limit is the tightest constraint so far towards the end of reionization.
%\hl{At $\langle x_{\rm HI}\rangle=0.1$, the lower edge of our 68\% joint credible region is $95.8\,\mathrm{K}$, compared with $26.9\,\mathrm{K}$ from \v{S}oltinsk\'y et al.}\cite{Soltinsky:2026yor}.
Nevertheless, the interpretation rests on several approximations, which we discuss below.

%, both through posterior credible regions and through the prior-independent ratio $\mathcal{Q}$ (Fig.~\ref{fig:inference}).
%Because our forward models resolve the small-scale structures that dominate the absorption, these bounds are a factor of several tighter than previous inferences from the same data, strengthening the conclusion that cold, substantially neutral gas is disfavoured at $z\lesssim5.80$\cite{Soltinsky:2026yor,Kongprachaya:2026evs}. 

%caveats
%mz1: we directly use null detection instead of observational data from uGMRT
Our analysis does not use the measured uGMRT residuals or the noise covariance estimated from off-source spectra.
Instead, we treat the data as a null detection with zero forest signal and Gaussian white noise.
%Rather than analysing the measured uGMRT residuals and the noise covariance estimated from off-source spectra, we treat the data as a null detection with zero forest signal and Gaussian white noise.
The measured 1D power spectrum is broadly consistent with the white-noise level of $\sigma=3.62\,\mathrm{mJy\,beam^{-1}}$ (Fig.~9 of Ref.~\cite{Soltinsky:2026yor}) for $57.2\lesssim\kappa_\nu\lesssim 514.7\,\mathrm{MHz}^{-1}$.
Residual excess power beyond the white noise, which likely reflects residual systematic effects, lies outside the range used here. %
Therefore, we do not expect significant change in our results if we use the measured uGMRT residual. 
For the same reason, we do not model instrumental effects for the modes used here. %
%\hl{We do not expect the observed uGMRT data to change our results significantly. 
%For the same reason, we do not model instrumental effects for the modes used here.}
%\mz{how about ``We do not expect significant change in our results if using the measured uGMRT residuals''?}
%\BY{The meaning of these highted sentence is not very clear.}
%\cz{MZ explained the reason in the sentence before it, as "The residual excess power beyond the white noise, which likely reflects residual systematic effects, lies outside the range used here. "}
%mz2: in our sim, we include uv ionization in a postprocessing & model denpendent

Towards the end of reionization at $z\sim 5.6$, ionized bubbles larger than the size of our simulation box are expected to exist.
Such bubbles can entirely remove absorption signals over the corresponding frequency range.
We account for their impact in post-processing, adjusting only the amplitude of the forest power and its sample variance.
This treatment ignores any correlation between the bubble positions and the density field in our simulation box, as well as possible radiative feedback.
Our constraints therefore depend on the adopted bubble model and are not model-independent in this respect.
Quantifying the possible impact of large ionized bubbles would require high-resolution zoom-in simulations, which are computationally expensive.
%\ydx{(To be revised..)}

%mz3: foreground?
In our analysis, we do not include the effect of residual foregrounds. 
The 21-cm forest is intrinsically less affected by foreground contamination\cite{Carilli:2002ky}. 
Furthermore, for uGMRT, the modes that may be contaminated by foreground and sidelobe leakage are restricted to $\kappa_\nu\lesssim1.0\,\mathrm{MHz}^{-1}$\cite{Soltinsky:2026yor}, far below the range analysed here. 

Our inference requires that a neutral hydrogen patch, whose thermal state we aim to constrain, {\it does} reside along the line of sight towards J352--15. %
Subsequent analysis of the absorption feature in the optical spectrum of J352--15 suggests that it is a ghostly damped Ly$\alpha$ (DLA) system~\cite{2025ApJ...985...34R}, which might also arise from gas associated with the quasar's host or proximate galaxies~\cite{2021MNRAS.502.3855L}. %
Our analysis proceeds under the assumption that this absorber is the intergalactic neutral patch we seek. %
If future observations confirm its galactic origin, our interpretation of the null detection as a constraint on the IGM temperature would need to be revisited.

%mz4: and one sightline offer a limited constratin

Despite these limitations, our results clarify what a 21-cm forest null detection measures when small-scale structures are included.
The forest traces the thermal distribution of the absorbing gas rather than the mean IGM temperature alone.
Gravitational collapse and shocks preferentially heat the denser gas, leaving colder, mildly overdense gas to dominate the optical depth.
X-rays instead heat the remaining diffuse gas and strongly suppress the forest power even when the mean temperature changes little (Figs.~\ref{fig:tau_1Dps} and~\ref{fig:tau_scatter}).

%A statistical detection
%\BY{what is ``statistical detection''?}\mz{opposite to null detection}
A detection of 21-cm forest signal with statistical significance would turn these one-sided bounds into a measurement of the amplitude and shape of $\kappa_\nu P_\nu$.
Such measurements may replace the prior-dependent bounds reported here with a closed posterior.
Moreover, the relative contribution of shock dissipation and X-ray heating may also be measured through their distinct imprints on the forest (Fig.~\ref{fig:tau_scatter}): shocks suppress the strongest absorption features while X-rays flatten the full optical-depth range.
%Moreover, shock heating and X-ray heating leave distinct imprints on the forest as reflected in Figs.~\ref{fig:tau_1Dps}.

%\section{Summary and Conclusions}
\section{Methods}\label{methods}

\subsection{The 21-cm forest signal}
\label{sec:21cm_forest}
Neutral hydrogen along the sightline to a high-redshift radio source absorbs continuum photons through its hyperfine transition, producing the 21-cm forest \cite{Carilli:2002ky,Furlanetto:2002ng}.
Spatial variations in neutral hydrogen density, spin temperature, and velocity imprint frequency-dependent absorption, characterized by the optical depth $\tau$.
The thermally broadened optical depth contributed from one SPH particle $j$ at $\nu$ is given by\cite{Furlanetto:2002ng,Xu:2010us,Soltinsky:2024mzy},
\begin{equation}
\tau_j(\nu)=
\frac{3h_{\rm P}c^3A_{10}}{32\pi^{3/2} k_{\rm B}\nu_{21}^{2}}
\frac{\mathcal{N}_{{\rm HI},j}}{b_jT_{{\rm S},\,j}}
\int dx W(r;h_j)\exp\left\{-\frac{[v(\nu)-v_{\parallel,j}]^2}{b^2_j}\right\}
\,,
\label{eq:forest_tau}
\end{equation}
where $\nu_{21}=1420.4\,\mathrm{MHz}$ is the transition frequency, $A_{10}=2.869\times10^{-15}\,\mathrm{s}^{-1}$ is the spontaneous transition rate, $\mathcal{N}_{{\rm HI},j}$ is the number of neutral hydrogen atoms represented by particle $j$, $T_{{\rm S},j}$ is the spin temperature, $W(r;h_j)$ is the normalized Wendland C4 kernel\cite{Dehnen:2012kq}, $h_j$ is the smoothing length of particle $j$, $b_j=(2k_{\rm B}T_{{\rm K},j}/m_{\rm H})^{1/2}$ is the Doppler parameter, and $v_{\parallel,j}$ is the line-of-sight velocity. 
We adopt the saturated-coupling limit and set $T_{{\rm S},j}=T_{{\rm K},j}$, motivated by the strong Ly$\alpha$ background expected at these redshifts. 
We hold the line-of-sight peculiar velocity and temperature of each particle constant within its smoothing kernel. 
The coordinate $x$ is related to the radius $r$ by $r^2=x^2+b^2_{{\rm imp},j}$, where $b_{{\rm imp},j}$ is the impact parameter. Therefore, the optical depth at $\nu$ is the sum over all particles whose smoothing kernels intersect the sightline, i.e., $\tau(\nu) =\sum_j^{\rm total}\tau_j(\nu)$. %
If we bin particles by baryon overdensity $\Delta_{\rm b}$ and gas temperature $T_{\rm K}$, the fraction $f_{\tau}$ of the total accumulated optical depth over the frequency range is given by:
\begin{equation}
    f_\tau(\Delta_{\rm b}, T_{\rm K}) = \frac{\sum_j^{\rm bin}\int_\nu\tau_j(\nu)}{\sum_j^{\rm total}\int_\nu\tau_j(\nu)}
\end{equation}

%%%%%%%%%%%%%%%%%%%%%%%%%%%%%%%%%%%%%%%%%%%%%%%%%%%
\iffalse
\cz{To quantify the contributions of gas at different densities and
temperatures in Fig.~\ref{fig:tau_scatter}, we group particles
intersecting 100 sightlines into bins of width 0.1 dex in both
$\log_{10}\Delta_{\rm b}$ and $\log_{10}(T_{\rm K}/{\rm K})$.
For each model, we define
$$
w_{j\ell}\equiv
\int_{-\infty}^{+\infty}\tau_{j\ell}(v)\,{\rm d}v,
\qquad
f_{\tau,ab}=
\frac{\displaystyle\sum_{\ell=1}^{100}
      \sum_{j\in B_{ab}}w_{j\ell}}
     {\displaystyle\sum_{\ell=1}^{100}
      \sum_j w_{j\ell}},
$$
where $\ell$ labels sightlines, $j$ labels contributing particles,
and $B_{ab}$ denotes a density--temperature bin.
Here, $\tau_{j\ell}(v)$ is the optical-depth contribution of
particle $j$ along sightline $\ell$, expressed in velocity space.
The denominator includes all bins, so that
$\sum_{ab}f_{\tau,ab}=1$}.
\fi

\subsection{External X-ray Background}
In order to include X-ray heating and ionization, we modify GADGET-4 and inject a spatially uniform external X-ray background, whose emissivity depends on redshift and is given by Ref~\cite{Xu:2010us},
\begin{equation}
\frac{2}{3}\frac{\epsilon_{\rm X}(\nu,z)}{k_{\rm B}n_{\rm b}H(z)}=
5\times10^4\,\mathrm{K}\,f_{\rm X} \gamma(\nu)\left(\frac{f_\star}{0.1}
\frac{{\rm d}f_{\rm coll}/{\rm d}z}{0.01}\frac{1+z}{10}\right),
\label{eq:xray_energy_input}
\end{equation}
where $n_{\rm b}$ is the total baryon number density, $\gamma(\nu)$ is the source spectral energy distribution, $f_{\rm coll}$ is the collapse fraction, and $f_\star$ is the star formation efficiency. We evaluate $f_{\rm coll}$ above the mass threshold $M_{\min}$ for atomic-cooling virial temperature $T_{\rm vir}=10^4\,\mathrm{K}$, using the Sheth--Tormen mass function \cite{Sheth:1999mn}.
We use a mass-dependent $f_\star$ from Ref~\cite{Salvadori:2008ju} at the corresponding threshold halo mass $M_{\min}$.
We assume a power-law spectral energy distribution
$\gamma(\nu)\propto(\nu/\nu_0)^{-1.5}$, normalized such that
$\int_{\nu_0}^{\infty}\gamma(\nu)\,{\rm d}\nu=1$,
where $h\nu_0=0.2\,\mathrm{keV}$.
%In practice, we truncate the emitted spectrum at $10\,\mathrm{keV}$.

%Using the corresponding comoving emissivity, $\epsilon_{\nu'}(z')$,
The specific X-ray background intensity at redshift $z$ is obtained by integrating $\epsilon_{\rm X}$ over higher redshifts, accounting for cosmological redshifting and absorption by the intervening IGM
as follows~\cite{Mirocha:2014faa},
\begin{equation}
    J(\nu,z)
    =
    \frac{c(1+z)^3}{4\pi}
    \int_z^{z_{\max}}
    \frac{\epsilon_{\rm X}(\nu',z')}
    {(1+z')H(z')}
    \exp[-\tau_{\rm X}(\nu,z,z')]\,{\rm d}z',\label{eq:xray_background_intensity}
\end{equation}
where $\nu'=\nu(1+z')/(1+z)$ is the photon frequency at emission redshift $z'$ and $\tau_{\rm X}(\nu,z,z')$ is the optical depth from $z'$ to $z$. %
We adopt $z_{\max}=80$ as the upper limit of the redshift integration. %
Since the background intensity is determined by the global history instead of the evolution in the local patch, we assume a tanh reionization history with midpoint $z_{\rm re}=7.67$ and duration $\Delta z=0.5$ inferred from Ref.~\cite{Planck:2018vyg} to compute $\tau_{\rm X}$. %
Following Ref.~\cite{Mesinger:2010ne}, we approximate the attenuation factor $\exp(-\tau_{\rm X})$ as a step function, with photons assumed to propagate unattenuated for $\tau_{\rm X}<1$ and to be fully absorbed otherwise.

Taking into account both primary and secondary ionization, we evaluate the X-ray ionization rate $\Gamma_{{\rm X},i}$ for each absorbing species $i$ (or $j$), including H\,I, He\,I and He\,II, and the total heating rate $H_{\rm X}$.
Following Refs.~\cite{Mirocha:2014faa,Gnedin:2022eza}, these rates can be written as
\begin{equation}
\begin{split}
\Gamma_{{\rm X},i}
={}&
4\pi 
\int_{\nu_{\min}}^{\nu_{\max}}
\frac{J(\nu,z)}{h\nu}\sigma_i(\nu)\,{\rm d}\nu \\
&+
4\pi f_{{\rm ion},i}(x_{\rm e})
\sum_j\frac{n_j}{n_i} 
\int_{\nu_{\min}}^{\nu_{\max}}\frac{h\nu-E_j}{E_i}
\frac{J(\nu,z)}{h\nu}\sigma_j(\nu)
\,{\rm d}\nu,
\end{split}
\label{eq:xray_ionization_rate}
\end{equation}
and
\begin{equation}
H_{\rm X}
= 4\pi f_{\rm heat}(x_{\rm e})
\sum_i n_i
\int_{\nu_{\min}}^{\nu_{\max}}\left(h\nu-E_i\right)
\frac{J(\nu,z)}{h\nu}\sigma_i(\nu)
{\rm d}\nu ,
\label{eq:xray_heating_rate}
\end{equation}
where $x_{\rm e}$ is the local ionized fraction, $n_i$, $\sigma_i$ and $E_i=h\nu_i$ are the number density, photoionization cross section and ionization threshold energy of species $i$, respectively, and the sum over $j$ includes
H\,I, He\,I and He\,II. %
%The first term in equation~(\ref{eq:xray_ionization_rate})
%describes primary photoionization, whereas the second term
%describes secondary ionization by the fast photoelectrons
%produced through primary ionization by all three species.
The fractions of fast-photoelectron energy deposited into ionization, $f_{{\rm ion},i}(x_{\rm e})$, and heating, $f_{\rm heat}(x_{\rm e})$, are estimated using the fitting formulae given in Ref.~\cite{Shull_1985}.
These source terms enter the local ionization-equilibrium and thermal-energy calculations in GADGET-4, following the framework of Ref.~\cite{1996ApJS..105...19K}, together with
the hydrodynamic evolution.
%Taking into account the primary and secondary ionization, we evaluate the X-ray ionization rate $\Gamma_{{\rm X}i}$ contributing to species $i$ (HI, HII, HeI, and HeII), weighted by their cross sections,  and the total heating rate $H_{\rm X}$. The energy fraction of the fast photoelectrons deposited in ionization and heating is estimated using the fitting formula from Ref.~\cite{Shull_1985}. $\Gamma_{{\rm X}i}$ and $H_{\rm X}$ are then passed to GADGET-4, which evolves the ionization state and temperature of each gas particle following the procedures in Ref~\cite{1996ApJS..105...19K}, alongside particle motions in hydrodynamical evolutions. 
%\begin{equation}
%\Gamma_{\rm HII}(z) = \frac{\epsilon_{\rm X}(z)}{n_{\rm H}}\,
%                   \int_{E_{\rm min}}^{E_{\rm max}}
%                   (1+f_{\rm ion}\frac{E-E_{\rm HI}}{E_{\rm HI}})\,\sigma_{\rm HI}
%                   \frac{{\rm }L_E}{E}\,{\rm d}E,
%\label{eq:xray_ionization_rate}
%\end{equation}
%\begin{equation}
%H_{\rm heat}(z) = \frac{\epsilon_{\rm X}(z)}{n_{\rm tot}}\,
%                      \int_{E_{\rm min}}^{E_{\rm max}}
%                      f_{\rm heat}(E-E_{\rm HI})\,\sigma_{\rm HI}
%                      \frac{L_E}{E}\,{\rm d}E,
%\label{eq:xray_heating_rate}
%\end{equation}
%\mz{shall explicitly show how this leads to ionization and heating rate here}

\subsection{Simulations}
%\BY{Do we need to describe how we modify the GADGET-4 here? Because we never describe this elsewhere.}\mz{The external X-ray background is the main modification. I can tune Sec 4.2 and 4.3 to express this more explicitly.}
%\BY{Eq. 3 just give the X-ray emissivity, how it ionizes \& heats the gas is not given, we may also give this.}
%\mz{Not sure if this is way too technical}
We use this modified version of GADGET-4 \cite{Springel:2020plp} to run the cosmological simulations.
To balance spatial resolution and computational cost, we adopt a periodic comoving volume of $(1.1\,h^{-1}\,\mathrm{cMpc})^3$, containing $512^3$ dark matter particles and $512^3$ gas particles.
%\ydx{(Why do we choose this resolution and convergency tests...)}
%\mz{I see you point here. I think we do not need a convergence test here to support our choice of resolution. The reason why we choose this resolution is that it can resolve halo mass down to $10^5$, which is enough to include small-scale structures. }
%\mz{the convergency test is wrt to that smaller structure does not contribute in the current channels}
The simulation can resolve halos down to $\sim10^5 M_\odot$, which is enough to include small-scale contributions from minihalos and other surrounding structures. %
The initial conditions are generated at $z=50$ using MUSIC\cite{Hahn:2011uy}, with second-order Lagrangian perturbation theory (2LPT). 
We adopt a flat $\Lambda$CDM cosmology consistent with $\rm WMAP7$\cite{WMAP:2010qai}, with $\Omega_{\rm m}=0.276$, $\Omega_{\Lambda}=0.724$, $\Omega_{\rm b}=0.045$, $h=0.703$, $\sigma_8=0.811$ and $n_s=0.961$.

The hydrodynamic evolution also includes shock heating during structure formation. In GADGET-4\cite{Springel:2020plp}, shocks heat the surrounding gas through a time-dependent artificial-viscosity dissipation scheme\cite{2014MNRAS.443.1173H} in which the kinetic energy of shocks is converted into thermal energy. The strength of the viscosity dissipation is regulated by the artificial-viscosity parameter $\alpha$. %\ydx{Need some more explanation on how the shock heating is incorporated and the parameter $\alpha$.}\mz{TBD}
%\cz{Shock heating is captured by artificial-viscosity dissipation in the hydrodynamic solver, which converts kinetic energy into thermal energy in converging flows. Our runs use time-dependent particle viscosity, with the model parameter $\alpha$ setting their maximum strength. So $\alpha=0$ is a kind of numerical control with artificial-viscosity heating switched off.}
%X-ray heating and ionization use the rates of Eqs.~\eqref{eq:xray_ionization_rate}--\eqref{eq:xray_heating_rate}, which are interpolated across redshift in the simulation.
We vary the X-ray efficiency parameter $f_{\rm X}$ and artificial viscosity parameter $\alpha$ to generate 26 models (see Extended Data Table~\ref{tab:inference_model_grid}) used in our inference. 
For each model, we use ten snapshots spanning $5.38\leq z\leq5.80$ and interpolate the optical depth in redshift between snapshots along fixed sightlines to include redshift evolution.

\subsection{Mock quasar spectra}
\label{sec:mock_quasar_spectra}

We use our simulations to generate noise-free mock spectra of the radio-loud quasar J352--15 over 209.0--222.5 MHz, including absorption by the 21-cm forest.
We construct 4000 long sightlines through the periodic box, holding their randomly sampled starting points and directions fixed across all ten snapshots.
%\BY{What is the frequency range?}

For each snapshot, we calculate the optical depth on a fine grid, and then average the transmission over the observed frequency channels, i.e.,
\begin{equation}
\overline{F}({\nu_i})=\frac{1}{\Delta\nu}
\int_{\nu_i-\Delta\nu/2}^{\nu_i+\Delta\nu/2}
\exp[-\tau(\nu)]\,{\rm d}\nu,
\label{eq:channel_averaged_transmission}
\end{equation}
where $\Delta\nu\simeq6.1\,\mathrm{kHz}$ is the observed channel width. The noise-free mock quasar spectrum is $S_{\rm mock}(\nu_i)=S_{\rm QSO}(\nu_i)\overline{F}(\nu_i)$, where $S_{\rm QSO}(\nu)=110.6\,\mathrm{mJy}\times[\nu/(150\,\mathrm{MHz})]^{-0.89}$ is the continuum spectrum of the radio-loud quasar J352--15 without 21-cm absorption\cite{Soltinsky:2026yor}.

We also include the impact of large ionized bubbles in post-processing.
Assuming that bubbles larger than the simulation box occupy a volume fraction $f_{\rm bubble}$ and are randomly distributed, the effective volume averaged neutral fraction is reduced to $(1-f_{\rm bubble})\langle x_{\rm HI}\rangle_{\rm sim}$, where $\langle x_{\rm HI}\rangle_{\rm sim}$ is the volume-averaged neutral fraction in the simulation box.
A given sightline has probability $f_{\rm bubble}$ of lying inside an ionized region within each redshift interval.
Independently in each redshift bin, we then replace the mock flux of a randomly selected fraction $f_{\rm bubble}$ of the sightlines with the quasar continuum, $S_{\rm mock}(\nu_i)=S_{\rm QSO}(\nu_i)$, removing the 21-cm forest absorption at those frequencies.
In principle, the real quasar continuum spectrum is unknown. Therefore, we fit the mock spectra with a first-order polynomial, i.e.,
\begin{equation}
\begin{aligned}
\ln\!\left[\frac{S_{{\rm fit}}(\nu)}{\mathrm{mJy}}\right]
&=a_{0}+a_{1}\ln\!\left(\frac{\nu}{\nu_0}\right),
\end{aligned}
\label{eq:continuum_flux_fluctuation}
\end{equation}
Here $\nu_0=215.8\,\mathrm{MHz}$ is the reference frequency. The normalized flux fluctuation at each frequency channel after fitting, $\delta_{F}(\nu_i)=S_{\rm mock}(\nu_i)/S_{\rm fit}(\nu_i)-1$, can be regarded as the extracted 21-cm forest signal.
We have tested that using second- or third-order polynomials does not change our conclusion in this paper.
%\BY{This should be true, right?}\mz{Yes}

\subsection{One-dimensional power spectrum}
\label{sec:power_spectrum}

We compute the dimensionless one-dimensional power spectra $\kappa_\nu P_\nu$ from the normalized flux fluctuation $\delta_F(\nu)$.
%, defined at the end of Section~\ref{sec:mock_quasar_spectra}.
The power spectrum is given by
\begin{equation}
\begin{aligned}
%\widetilde{\delta}_F(\kappa_\nu)
%&=\int {\rm d}\nu\,\delta_F(\nu)
%\exp(-\mathrm{i}\kappa_\nu\nu),\\
\left\langle\widetilde{\delta}_F(\kappa_\nu)
\widetilde{\delta}_F^*(\kappa_\nu')\right\rangle
&=2\pi\delta_{\rm D}(\kappa_\nu-\kappa_\nu')P_\nu(\kappa_\nu),
\end{aligned}
\label{eq:windowed_forest_power}
\end{equation}
where $\kappa_\nu$ is the angular Fourier wavenumber conjugate to frequency, $\widetilde{\delta}_F$ is the Fourier transform of ${\delta}_F$, and $\delta_{\rm D}$ is the Dirac delta function. With frequency expressed in MHz, $P_\nu$ has units of MHz and $\kappa_\nu$ has units of $\mathrm{MHz}^{-1}$, so $\kappa_\nu P_\nu$ is dimensionless.
%\ydx{(give the formula here?)}\mz{@CZ}\cz{Done}

%where $\kappa_\nu=2\pi\eta$ is the angular wavenumber conjugate to frequency, with $\eta$ the Fourier-delay variable.
We divide each spectrum into 10 redshift bins and estimate the power separately in each redshift bin by averaging segmented Welch-windowed powers \cite{Welch:1967oth} to reduce artifacts due to the periodic box and Fourier transform.
For each sightline and redshift bin, we draw 10,000 short segments with uniformly random starting positions (with replacement).
The mean and variance of the estimated power are verified to be converged.
Each short segment contains 18 channels and yields 9 independent non-zero Fourier modes, giving 90 modes per sightline across the 10 redshift bins. To suppress cosmic variance, we further average over the 4000 sightlines to obtain the mean power. 

\subsection{Have we resolved sufficiently small-scale structures?}
\label{sec:resol_converg}
%why we need this test

As shown in Fig.~\ref{fig:tau_scatter}, the 21-cm forest signal receives a substantial contribution from small-scale, mildly overdense structures, which previous low-resolution simulations smooth out.
Our current run uses $512^3$ particles in a $(1.1\,h^{-1}\,{\rm cMpc})^3$ box, sufficient to resolve halos down to $\sim10^5\,M_\odot$.
To verify that this resolution captures sufficiently small-scale structures that contribute significantly to the forest power spectrum, we re-run the simulation with $f_{\rm X}=0.1$ and $\alpha=1$ at three additional particle numbers and compare the resulting power spectra.

We compare ${\kappa_\nu P_\nu}$ across four particle numbers ($128^3$, $256^3$, $512^3$ and $1024^3$) averaged over 4,000 matched sightlines through a $z=6$ snapshot in Figure~\ref{fig:resolution_convergence}.
%shows the comparison; the lower panel gives the fractional difference relative to the highest-resolution $1024^3$ run.
Across the nine Fourier modes, the fractional difference between the $512^3$ and $1024^3$ simulations is less than 6.4\%.
The discrepancy drops rapidly from $128^3$ to
$512^3$ and flattens above $512^3$, indicating that the dominant small-scale structures are well captured at our current resolution.
% However, \mz{placeholder for the convergence test, let me rewrite the discussion part and tune the structure of this paper first.}

\subsection{Inference framework}
\label{sec:inference_framework}

We use the noise-subtracted power spectrum to constrain the volume-averaged neutral fraction $\langle x_{\rm HI}\rangle$ and gas temperature $\langle T_{\rm HI}\rangle$ through posterior credible regions and likelihood ratio. 
We approximate the noise-subtracted power spectrum for a null-detection $\varnothing$ as zero.
Therefore, a Gaussian likelihood $\mathcal L$ is
\begin{equation}
\begin{aligned}
\mathcal L(\varnothing\mid
\langle x_{\rm HI}\rangle,\langle T_{\rm HI}\rangle)
&=\frac{1}{(2\pi)^{N_{\rm mode}/2}|\boldsymbol C_{\rm tot}|^{1/2}}\\
&\quad\times\exp\!\left(
-\frac{1}{2}\boldsymbol\mu^{\mathsf T}
\boldsymbol C_{\rm tot}^{-1}
\boldsymbol\mu\right),
\end{aligned}
\label{eq:forest_likelihood}
\end{equation}
where $N_{\rm mode}=90$ is the number of independent nonzero Fourier modes, $\boldsymbol\mu$ is the $\kappa_\nu P_\nu$ averaged over the 4000 sightlines, and $\boldsymbol C_{\rm tot}$ is the covariance matrix that includes the sample variance and white noise.
We estimate $\boldsymbol C_{\rm tot}$ directly from the 4000 sightlines, retaining all correlations between Fourier modes and redshift bins.
%For the model without forest absorption, we set $\boldsymbol\mu=\boldsymbol 0$ and use .
Extended Data Fig.~\ref{fig:covariance_components} shows the signal, noise and total covariance matrices for the four models of Figs.~\ref{fig:tau_1Dps} and~\ref{fig:tau_scatter}, computed with $f_{\rm bubble}=0$. Extended Data Figs.~\ref{fig:covariance_bubbles}--\ref{fig:covariance_bubbles_090} show the same four models for $f_{\rm bubble}=0.1$, 0.5 and 0.9, respectively.
For the coldest IGM model, the sample variance dominates the diagonal and induces substantial positive correlations between neighbouring Fourier modes within each redshift bin.
For the hotter IGM models, the forest signal is weak compared with the noise, and $\boldsymbol C_{\rm tot}$ is close to the noise-only matrix, with only small off-diagonal terms.

\subsubsection{Posterior credible regions and likelihood ratios}
\label{sec:posterior_inference}
We adopt a joint prior that is uniform in the 2D parameter space of $\langle x_{\rm HI}\rangle$ and $\log_{10}(\langle T_{\rm HI}\rangle/\mathrm K)$, spanning the range over
\begin{equation}
\begin{aligned}
15\,\mathrm K&\leq\langle T_{\rm HI}\rangle\leq10^4\,\mathrm K,\\
0&\leq\langle x_{\rm HI}\rangle
\leq\langle x_{\rm HI}\rangle_{\rm sim}\,.
\end{aligned}
\label{eq:inference_prior_bounds}
\end{equation}
Here $\langle x_{\rm HI}\rangle_{\rm sim}$ is the neutral fraction of the simulation box for
%\BY{of the simulation box?}\mz{Yes} 
the model at that temperature. 
At fixed $\langle T_{\rm HI}\rangle$, varying $f_{\rm bubble}$ from zero to unity spans the full allowed neutral-fraction range, from $\langle x_{\rm HI}\rangle_{\rm sim}$ to zero. 
%The upper neutral-fraction bound is obtained from a shape-preserving piecewise cubic interpolation of the simulation relation in linear $\langle T_{\rm HI}\rangle$, extrapolated to $10^4\,\mathrm K$.
%Above the highest simulated temperature, $\langle T_{\rm HI}\rangle=9265\,\mathrm K$, we retain that model's $\boldsymbol\mu$ and $\boldsymbol C_{\rm tot}$ at each $f_{\rm UV}$.
%Expressed as a density with respect to ${\rm d}\langle x_{\rm HI}\rangle\,{\rm d}\langle T_{\rm HI}\rangle$,
Therefore, the prior density $\pi$ is
\begin{equation}
\pi(\langle x_{\rm HI}\rangle,\langle T_{\rm HI}\rangle)
\propto
\begin{cases}
\langle T_{\rm HI}\rangle^{-1}, & \text{within the allowed region},\\
0, & \text{otherwise}\,.
\end{cases}
\label{eq:inference_prior}
\end{equation}
%We fix a single normalization constant for the entire allowed region by requiring $\iint_{\rm allowed}\pi\,{\rm d}\langle x_{\rm HI}\rangle\,{\rm d}\langle T_{\rm HI}\rangle=1$.
According to Bayes' theorem, the posterior probability density $p$ is
\begin{equation}
\begin{aligned}
p(\langle x_{\rm HI}\rangle,\langle T_{\rm HI}\rangle
\mid\varnothing)
&\propto\mathcal L(\varnothing\mid
\langle x_{\rm HI}\rangle,\langle T_{\rm HI}\rangle)\\
&\quad\times\pi(\langle x_{\rm HI}\rangle,
\langle T_{\rm HI}\rangle).
\end{aligned}
\label{eq:forest_posterior}
\end{equation}
We convert the posterior density to $\left(\langle x_{\rm HI}\rangle, \log_{10}(\langle T_{\rm HI}\rangle/\mathrm K)\right)$ space and evaluate the 68\% and 95\% posterior credible regions over the full allowed prior range.
%including the Jacobian of the temperature transformation.
%We evaluate and normalize this density on a two-dimensional grid,
%using trapezoidal integration weights in
%$\langle x_{\rm HI}\rangle$ and
%$\log_{10}(\langle T_{\rm HI}\rangle/\mathrm K)$.
%The grid includes the exact zero-neutral-fraction boundary and both
%temperature limits; its integral over the full allowed region equals unity.
%We calculate the 68\% and 95\% highest-posterior-density credible regions in the coordinates used for the prior over the full allowed range.

In order to report a prior-independent metric, we define the likelihood ratio $\mathcal{Q}$ with respect to the noise-only case as
\begin{equation}
\mathcal{Q}(\langle x_{\rm HI}\rangle,\langle T_{\rm HI}\rangle)
=\frac{\mathcal L(\varnothing\mid
\langle x_{\rm HI}\rangle,\langle T_{\rm HI}\rangle)}
{{\mathcal L}_{\rm noise}}.
\label{eq:relative_likelihood}
\end{equation}
When the forest signal is negligible, $\mathcal{Q}$ approaches unity, while a strong forest signal yields $\mathcal{Q}\ll1$. Regions with $\mathcal{Q}\le0.05$ are strongly disfavoured, though these are likelihood ratios rather than posterior credible probabilities.
%Here $\mathcal{Q}=1$ when the forest signal vanishes.
%We also show contours of $\mathcal{Q}=0.10$ and $0.05$ to describe the relative
%likelihood of individual models.
%These likelihood ratios are distinct from posterior credible
%probabilities \cite{Gariazzo:2019xhx}.

\backmatter
% Back-matter headings are independent sections in the PDF bookmarks.
\makeatletter
\def\toclevel@subparagraph{1}
\makeatother

%\bmhead{Data Availability}
%The main data that support the results in this work will be available in a ScienceDB repository. 

%\bmhead{Code Availability}
%The GADGET-4 code is available at \url{https://wwwmpa.mpa-garching.mpg.de/gadget4/}. The modified version and the codes for simulating 21-cm forest signals are available from the corresponding authors upon reasonable request.

%\bmhead{Additional information} Correspondence and requests for materials should be addressed to Meng Zhou, Yidong Xu, or Bin Yue.

%\bmhead{Author contributions} C.Z. ran the simulations, performed most of the computation and analysis, and wrote part of the paper. M.Z. led the study and wrote the majority of the paper. B.Y. and Y.X. initiated the project. B.Y., Y.X., W.H., and X.C. contributed to the writing of the paper and supervised the study. All authors discussed the results and commented on the paper.

\bmhead{Acknowledgements}

This work is supported by the NSFC grants No. 12533001, China's Space Origins Exploration Program Nos. GJ11010405 and GJ11010401, the NSFC International (Regional) Cooperation and Exchange Project No. 12361141814, the NSFC group grant 12421003, 
the National Key R\&D Program of China No. 2022YFF0504300, and the Specialized Research Fund for State Key Laboratory of Radio Astronomy and Technology. This work was carried out at the National Supercomputer Center in Tianjin, and the calculations were performed on the Tianhe new generation supercomputer.
%B.Y. \& X.C. acknowledge the support by  .
%\mz{PLz confirm the acknowledgement}


\begin{appendices}

%\section{Appendix A}\label{ed}

\begin{table}[h!]
\centering
\caption{\textbf{Simulation models used for inference.}
Each row is a model specified by the X-ray efficiency $f_{\rm X}$ and the artificial-viscosity coefficient $\alpha$.
$\langle T_{\rm HI}\rangle$ is the volume-averaged gas temperature and $\langle x_{\rm HI}\rangle_{\rm sim}$ the volume-averaged neutral fraction, both evaluated at $z=5.6$ and before the post-processing of large ionized bubbles. %
}

\small
\begin{tabular*}{\textwidth}
{@{\extracolsep{\fill}}cccc}
\toprule
$f_{\rm X}$ & $\alpha$ & $\langle T_{\rm HI}\rangle\,[\mathrm K]$
& $\langle x_{\rm HI}\rangle_{\rm sim}$ \\
\midrule
0 & 0 & 2.959 & 1.000 \\
0 & 0.1 & 18.174 & 1.000 \\
0 & 0.25 & 27.611 & 1.000 \\
0 & 0.5 & 34.389 & 1.000 \\
0 & 0.75 & 36.910 & 1.000 \\
0 & 1 & 38.170 & 1.000 \\
0.0001 & 1 & 38.216 & 0.999 \\
0.0002 & 1 & 38.374 & 0.999 \\
0.0003 & 1 & 38.518 & 0.999 \\
0.0004 & 1 & 38.693 & 0.999 \\
0.0006 & 1 & 39.059 & 0.998 \\
0.0008 & 1 & 39.447 & 0.998 \\
0.001 & 1 & 39.832 & 0.998 \\
0.002 & 1 & 41.999 & 0.997 \\
0.004 & 1 & 46.799 & 0.996 \\
0.007 & 1 & 54.877 & 0.994 \\
0.014 & 1 & 76.663 & 0.989 \\
0.027 & 1 & 122.520 & 0.981 \\
0.05 & 1 & 211.929 & 0.968 \\
0.1 & 1 & 421.476 & 0.946 \\
0.2 & 1 & 875.510 & 0.912 \\
0.3 & 1 & 1371.457 & 0.886 \\
0.6 & 1 & 2853.945 & 0.826 \\
1 & 1 & 4574.692 & 0.771 \\
2 & 1 & 7704.925 & 0.683 \\
6 & 1 & 9492.643 & 0.541 \\

\bottomrule
\end{tabular*}
\footnotetext{\textbf{Note.} The coldest model, with neither shock nor X-ray heating, has $\langle T_{\rm HI}\rangle\simeq3\,\mathrm{K}$, below the lower bound of $15\,\mathrm{K}$ adopted for the temperature prior (see Methods).
It is retained in the grid so that interpolation between it and the next model, at $\langle T_{\rm HI}\rangle\simeq18\,\mathrm{K}$, spans the prior boundary.
Models with $\langle T_{\rm HI}\rangle<15\,\mathrm{K}$ therefore lie outside the adopted prior range and carry negligible posterior weight.
\label{tab:inference_model_grid}
}
%\footnotetext{Note: Entries written as $1-\delta$ are shorthand for $\langle x_{\rm HI}\rangle_{\rm sim}=1-\delta$, used where the deviation from unity is below the precision of the tabulated decimals.}
\end{table}




\clearpage
\begin{figure}[h]
\centering
\includegraphics[width=125mm]{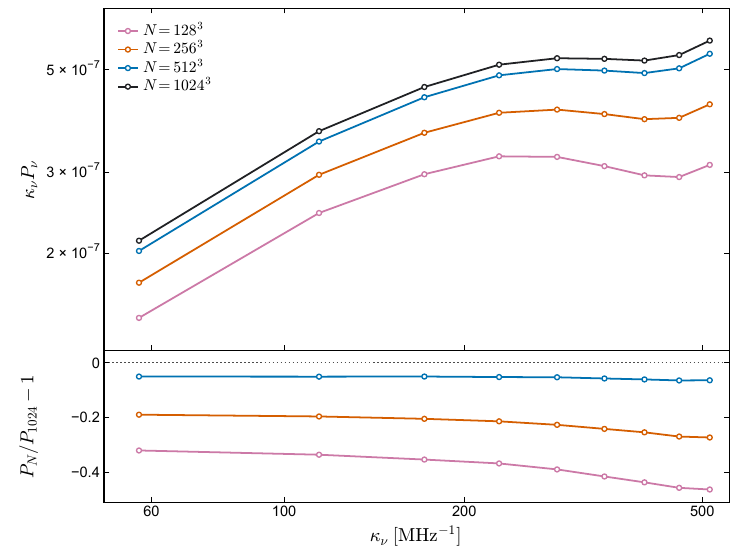}
\caption{\textbf{Resolution convergence of the 21-cm forest power spectrum.} The upper panel shows the dimensionless power $\kappa_\nu P_\nu$ averaged over 4,000 sightlines through a snapshot at $z=6$ with $f_{\rm X}=0.1$ and $\alpha=1$. The lower panel shows the fractional difference relative to the case with the finest resolution, i.e., $N=1024^3$.}
\label{fig:resolution_convergence}
\end{figure}

\begin{figure}[h!]
\centering
\begingroup%
\def\SupCovPanelPath{figure}%
\setlength{\unitlength}{1mm}%
\begin{picture}(125,90)(0,0)%
\put(0.100000,59.200000){\makebox(0,0)[lb]{\includegraphics[pagebox=mediabox]{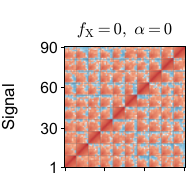}}}%
\put(0.100000,33.700000){\makebox(0,0)[lb]{\includegraphics[pagebox=mediabox]{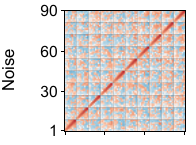}}}%
\put(0.100000,0.300000){\makebox(0,0)[lb]{\includegraphics[pagebox=mediabox]{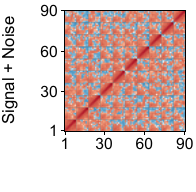}}}%
\put(33.300000,59.200000){\makebox(0,0)[lb]{\includegraphics[pagebox=mediabox]{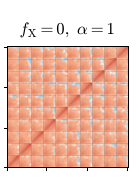}}}%
\put(33.300000,33.700000){\makebox(0,0)[lb]{\includegraphics[pagebox=mediabox]{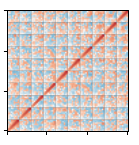}}}%
\put(33.300000,0.300000){\makebox(0,0)[lb]{\includegraphics[pagebox=mediabox]{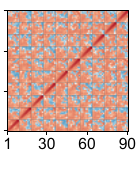}}}%
\put(56.800000,59.200000){\makebox(0,0)[lb]{\includegraphics[pagebox=mediabox]{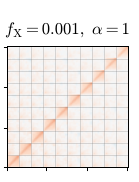}}}%
\put(56.800000,33.700000){\makebox(0,0)[lb]{\includegraphics[pagebox=mediabox]{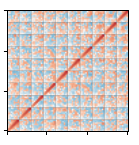}}}%
\put(56.800000,0.300000){\makebox(0,0)[lb]{\includegraphics[pagebox=mediabox]{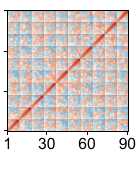}}}%
\put(80.300000,59.200000){\makebox(0,0)[lb]{\includegraphics[pagebox=mediabox]{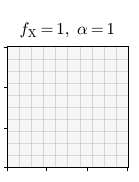}}}%
\put(80.300000,33.700000){\makebox(0,0)[lb]{\includegraphics[pagebox=mediabox]{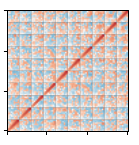}}}%
\put(80.300000,0.300000){\makebox(0,0)[lb]{\includegraphics[pagebox=mediabox]{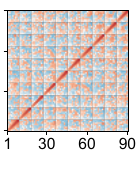}}}%
\put(104.100000,7.900000){\makebox(0,0)[lb]{\includegraphics[pagebox=mediabox]{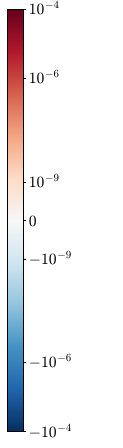}}}%
\put(3.500000,36.000000){\makebox(0,0)[lb]{\includegraphics[pagebox=mediabox]{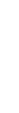}}}%
\end{picture}%
\endgroup%
% Resolved: four model columns and three component rows.
% \mz{A 4 by 3 figure seems better, instead the current 3 by 4.}\cz{OK}
\caption{\textbf{Covariance of the power spectra after continuum fitting.}
From left to right, the four columns correspond to models with $(f_{\rm X},\alpha)=(0,0)$, $(0,1)$, $(0.001,1)$ and $(1,1)$, all with $f_{\rm bubble}=0$. 
From top to bottom, the three rows correspond to the signal, the noise, and the sum of the two.
Colors show the dimensionless covariance estimated across 4000 mock sightlines (Methods). 
Each $90\times90$ matrix contains ten redshift-bin blocks of nine Fourier modes ordered by increasing $\kappa_\nu$, with the bin number increasing with frequency.}
%Signal and noise are added to the spectrum before continuum fitting
%and power-spectrum estimation. All models share one set of noise spectra with independent Gaussian
%channel noise of standard deviation
%$\sigma_N=3.62\,\mathrm{mJy\,beam^{-1}}$.}
\label{fig:covariance_components}
\end{figure}

\clearpage
\begin{figure}[H]
\centering
\begingroup%
\providecommand{\SupCovPanelPath}{figure}%
\setlength{\unitlength}{1mm}%
\begin{picture}(125,90)(0,0)%
\put(0.100000,59.200000){\makebox(0,0)[lb]{\includegraphics[page=1,pagebox=mediabox]{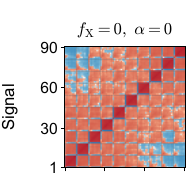}}}%
\put(33.300000,59.200000){\makebox(0,0)[lb]{\includegraphics[page=2,pagebox=mediabox]{CovModels_f010_panels.pdf}}}%
\put(56.800000,59.200000){\makebox(0,0)[lb]{\includegraphics[page=3,pagebox=mediabox]{CovModels_f010_panels.pdf}}}%
\put(80.300000,59.200000){\makebox(0,0)[lb]{\includegraphics[page=4,pagebox=mediabox]{CovModels_f010_panels.pdf}}}%
\put(0.100000,33.700000){\makebox(0,0)[lb]{\includegraphics[page=5,pagebox=mediabox]{CovModels_f010_panels.pdf}}}%
\put(33.300000,33.700000){\makebox(0,0)[lb]{\includegraphics[page=6,pagebox=mediabox]{CovModels_f010_panels.pdf}}}%
\put(56.800000,33.700000){\makebox(0,0)[lb]{\includegraphics[page=7,pagebox=mediabox]{CovModels_f010_panels.pdf}}}%
\put(80.300000,33.700000){\makebox(0,0)[lb]{\includegraphics[page=8,pagebox=mediabox]{CovModels_f010_panels.pdf}}}%
\put(0.100000,0.300000){\makebox(0,0)[lb]{\includegraphics[page=9,pagebox=mediabox]{CovModels_f010_panels.pdf}}}%
\put(33.300000,0.300000){\makebox(0,0)[lb]{\includegraphics[page=10,pagebox=mediabox]{CovModels_f010_panels.pdf}}}%
\put(56.800000,0.300000){\makebox(0,0)[lb]{\includegraphics[page=11,pagebox=mediabox]{CovModels_f010_panels.pdf}}}%
\put(80.300000,0.300000){\makebox(0,0)[lb]{\includegraphics[page=12,pagebox=mediabox]{CovModels_f010_panels.pdf}}}%
\put(104.100000,7.900000){\makebox(0,0)[lb]{\includegraphics[pagebox=mediabox]{SupCov_C_shared_colorbar.pdf}}}%
\end{picture}%
\endgroup%
\caption{\textbf{Same as Fig.~\ref{fig:covariance_components} but for $f_{\rm bubble}=0.1$.}}
\label{fig:covariance_bubbles}
\end{figure}

\clearpage
\begin{figure}[H]
\centering
\begingroup%
\providecommand{\SupCovPanelPath}{figure}%
\setlength{\unitlength}{1mm}%
\begin{picture}(125,90)(0,0)%
\put(0.100000,59.200000){\makebox(0,0)[lb]{\includegraphics[page=1,pagebox=mediabox]{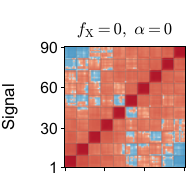}}}%
\put(33.300000,59.200000){\makebox(0,0)[lb]{\includegraphics[page=2,pagebox=mediabox]{CovModels_f050_panels.pdf}}}%
\put(56.800000,59.200000){\makebox(0,0)[lb]{\includegraphics[page=3,pagebox=mediabox]{CovModels_f050_panels.pdf}}}%
\put(80.300000,59.200000){\makebox(0,0)[lb]{\includegraphics[page=4,pagebox=mediabox]{CovModels_f050_panels.pdf}}}%
\put(0.100000,33.700000){\makebox(0,0)[lb]{\includegraphics[page=5,pagebox=mediabox]{CovModels_f050_panels.pdf}}}%
\put(33.300000,33.700000){\makebox(0,0)[lb]{\includegraphics[page=6,pagebox=mediabox]{CovModels_f050_panels.pdf}}}%
\put(56.800000,33.700000){\makebox(0,0)[lb]{\includegraphics[page=7,pagebox=mediabox]{CovModels_f050_panels.pdf}}}%
\put(80.300000,33.700000){\makebox(0,0)[lb]{\includegraphics[page=8,pagebox=mediabox]{CovModels_f050_panels.pdf}}}%
\put(0.100000,0.300000){\makebox(0,0)[lb]{\includegraphics[page=9,pagebox=mediabox]{CovModels_f050_panels.pdf}}}%
\put(33.300000,0.300000){\makebox(0,0)[lb]{\includegraphics[page=10,pagebox=mediabox]{CovModels_f050_panels.pdf}}}%
\put(56.800000,0.300000){\makebox(0,0)[lb]{\includegraphics[page=11,pagebox=mediabox]{CovModels_f050_panels.pdf}}}%
\put(80.300000,0.300000){\makebox(0,0)[lb]{\includegraphics[page=12,pagebox=mediabox]{CovModels_f050_panels.pdf}}}%
\put(104.100000,7.900000){\makebox(0,0)[lb]{\includegraphics[pagebox=mediabox]{SupCov_C_shared_colorbar.pdf}}}%
\end{picture}%
\endgroup%
\caption{\textbf{Same as Fig.~\ref{fig:covariance_components} but for $f_{\rm bubble}=0.5$.}}
\label{fig:covariance_bubbles_050}
\end{figure}

\clearpage
\begin{figure}[H]
\centering
\begingroup%
\providecommand{\SupCovPanelPath}{figure}%
\setlength{\unitlength}{1mm}%
\begin{picture}(125,90)(0,0)%
\put(0.100000,59.200000){\makebox(0,0)[lb]{\includegraphics[page=1,pagebox=mediabox]{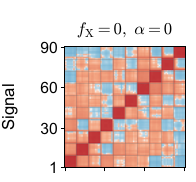}}}%
\put(33.300000,59.200000){\makebox(0,0)[lb]{\includegraphics[page=2,pagebox=mediabox]{CovModels_f090_panels.pdf}}}%
\put(56.800000,59.200000){\makebox(0,0)[lb]{\includegraphics[page=3,pagebox=mediabox]{CovModels_f090_panels.pdf}}}%
\put(80.300000,59.200000){\makebox(0,0)[lb]{\includegraphics[page=4,pagebox=mediabox]{CovModels_f090_panels.pdf}}}%
\put(0.100000,33.700000){\makebox(0,0)[lb]{\includegraphics[page=5,pagebox=mediabox]{CovModels_f090_panels.pdf}}}%
\put(33.300000,33.700000){\makebox(0,0)[lb]{\includegraphics[page=6,pagebox=mediabox]{CovModels_f090_panels.pdf}}}%
\put(56.800000,33.700000){\makebox(0,0)[lb]{\includegraphics[page=7,pagebox=mediabox]{CovModels_f090_panels.pdf}}}%
\put(80.300000,33.700000){\makebox(0,0)[lb]{\includegraphics[page=8,pagebox=mediabox]{CovModels_f090_panels.pdf}}}%
\put(0.100000,0.300000){\makebox(0,0)[lb]{\includegraphics[page=9,pagebox=mediabox]{CovModels_f090_panels.pdf}}}%
\put(33.300000,0.300000){\makebox(0,0)[lb]{\includegraphics[page=10,pagebox=mediabox]{CovModels_f090_panels.pdf}}}%
\put(56.800000,0.300000){\makebox(0,0)[lb]{\includegraphics[page=11,pagebox=mediabox]{CovModels_f090_panels.pdf}}}%
\put(80.300000,0.300000){\makebox(0,0)[lb]{\includegraphics[page=12,pagebox=mediabox]{CovModels_f090_panels.pdf}}}%
\put(104.100000,7.900000){\makebox(0,0)[lb]{\includegraphics[pagebox=mediabox]{SupCov_C_shared_colorbar.pdf}}}%
\end{picture}%
\endgroup%
\caption{\textbf{Same as Fig.~\ref{fig:covariance_components} but for $f_{\rm bubble}=0.9$.}}
\label{fig:covariance_bubbles_090}
\end{figure}

\clearpage

%\section{Supplementary information}\label{si}

\end{appendices}


\bibliography{21cmForestInfer}% common bib file

@article{Carilli:2002ky,
    author = "Carilli, C. and Gnedin, Nickolay Y. and Owen, F.",
    title = "{Hi 21cm absorption beyond the epoch of re-ionization}",
    eprint = "astro-ph/0205169",
    archivePrefix = "arXiv",
    doi = "10.1086/342179",
    journal = "Astrophys. J.",
    volume = "577",
    pages = "22--30",
    year = "2002"
}

@article{Furlanetto:2002ng,
    author = "Furlanetto, Steven and Loeb, Abraham",
    title = "{The 21 cm forest: Radio absorption spectra as a probe of the intergalactic medium before reionization}",
    eprint = "astro-ph/0206308",
    archivePrefix = "arXiv",
    doi = "10.1086/342757",
    journal = "Astrophys. J.",
    volume = "579",
    pages = "1--9",
    year = "2002"
}

@article{Furlanetto:2006dt,
    author = "Furlanetto, Steven",
    title = "{The 21 Centimeter Forest}",
    eprint = "astro-ph/0604223",
    archivePrefix = "arXiv",
    doi = "10.1111/j.1365-2966.2006.10603.x",
    journal = "Mon. Not. Roy. Astron. Soc.",
    volume = "370",
    pages = "1867--1875",
    year = "2006"
}

@article{Xu:2009dr,
    author = "Xu, Yidong and Chen, Xuelei and Fan, Zuhui and Trac, Hy and Cen, Renyue",
    title = "{The 21 cm Forest as a Probe of the Reionization and the Temperature of the Intergalactic Medium}",
    eprint = "0904.4254",
    archivePrefix = "arXiv",
    primaryClass = "astro-ph.CO",
    doi = "10.1088/0004-637X/704/2/1396",
    journal = "Astrophys. J.",
    volume = "704",
    pages = "1396--1404",
    year = "2009"
}

@article{Xu:2010us,
    author = "Xu, Yidong and Ferrara, Andrea and Chen, Xuelei",
    title = "{The earliest galaxies seen in 21 cm line absorption}",
    eprint = "1009.1149",
    archivePrefix = "arXiv",
    primaryClass = "astro-ph.CO",
    doi = "10.1111/j.1365-2966.2010.17579.x",
    journal = "Mon. Not. Roy. Astron. Soc.",
    volume = "410",
    pages = "2025--2042",
    year = "2011"
}

@article{Semelin:2015wca,
    author = "Semelin, Benoit",
    title = "{Detailed modelling of the 21-cm forest}",
    eprint = "1510.02296",
    archivePrefix = "arXiv",
    primaryClass = "astro-ph.CO",
    doi = "10.1093/mnras/stv2312",
    journal = "Mon. Not. Roy. Astron. Soc.",
    volume = "455",
    number = "1",
    pages = "962--973",
    year = "2016"
}

@misc{Kongprachaya:2026evs,
    author = "Kongprachaya, Chanasorn and Bernardi, Gianni and Ceccotti, Emilio and Mesinger, Andrei and Ciardi, Benedetta and Smirnov, Oleg M.",
    title = "{The burgeoning rise of the 21-cm forest I: constraints on the optical depth of the intergalactic medium at $5.38 < z < 5.84$}",
    month = "7",
    year = "2026",
    note = {Preprint at \url{https://arxiv.org/abs/2607.20371}}
}

@misc{Soltinsky:2026yor,
    author = "{\v{S}}oltinsk{\'y}, Tom{\'a}{\v{s}} and others",
    title = "{Forest without Trees is still Fruitful: Constraints on the thermal state of the neutral IGM at $z\approx5.6$ with the 21-cm forest power spectrum}",
    eprint = "2607.15341",
    archivePrefix = "arXiv",
    primaryClass = "astro-ph.CO",
    month = "7",
    year = "2026",
    note = {Preprint at \url{https://arxiv.org/abs/2607.15341}}
}

@article{Soltinsky:2024mzy,
    author = "{\v{S}}oltinsk{\'y}, Tom{\'a}{\v{s}} and Kulkarni, Girish and Tendulkar, Shriharsh P. and Bolton, James S.",
    title = "{Prospects of a statistical detection of the 21-cm forest and its potential to constrain the thermal state of the neutral IGM during reionization}",
    eprint = "2412.06879",
    archivePrefix = "arXiv",
    primaryClass = "astro-ph.CO",
    doi = "10.1093/mnras/staf026",
    journal = "Mon. Not. Roy. Astron. Soc.",
    volume = "537",
    number = "1",
    pages = "364--378",
    year = "2025"
}

@article{Springel:2020plp,
    author = {Springel, Volker and Pakmor, R{\"u}diger and Zier, Oliver and Reinecke, Martin},
    title = "{Simulating cosmic structure formation with the gadget-4 code}",
    eprint = "2010.03567",
    archivePrefix = "arXiv",
    primaryClass = "astro-ph.IM",
    doi = "10.1093/mnras/stab1855",
    journal = "Mon. Not. Roy. Astron. Soc.",
    volume = "506",
    number = "2",
    pages = "2871--2949",
    year = "2021"
}

@INCOLLECTION{Cang:2026jgs,
       author = {{Cang}, Junsong and {Ciardi}, Benedetta and {Maity}, Barun and {Nishizawa}, Atsushi J. and {Niu}, Qi and {Shao}, Yue and {Shaw}, Abinash Kumar and {Shimabukuro}, Hayato and {{\v{S}}oltinsk{\'y}}, Tom{\'a}{\v{s}} and {Sun}, Tian-Yang and et al.},
        title = "{Exploring the Cosmic Dawn through the 21cm Forest and High-redshift Radio Sources with the SKA}",
    booktitle = {Advancing Astrophysics with the SKA - II},
         year = 2026,
       editor = {{Bonaldi}, Anna and {Bourke}, Tyler L. and {Hartley}, Philippa and {An}, Tao and {Audard}, Marc and {Bayandina}, Olga and {Bellomo}, Nicola and {Bianchi}, Eleonora and {Burgay}, Marta and {Callingham}, Joseph and et al.},
          eid = {135},
        pages = {135},
          doi = {10.48550/arXiv.2606.24665},
       adsurl = {https://scixplorer.org/abs/2026aask.bookE.135C}
}

@article{Gupta:2017,
    author = "Gupta, Y. and Ajithkumar, B. and Kale, H. S. and Nayak, S. and Sabhapathy, S. and Sureshkumar, S. and others",
    title = "{The upgraded GMRT: opening new windows on the radio Universe}",
    journal = "Current Science",
    volume = "113",
    number = "4",
    pages = "707--714",
    year = "2017"
}

@article{Haarlem:2013,
    author = "van Haarlem, M. P. and Wise, M. W. and Gunst, A. W. and others",
    title = "{LOFAR: The LOw-Frequency ARray}",
    journal = "Astron. Astrophys.",
    volume = "556",
    pages = "A2",
    year = "2013",
    eprint = "1305.3550",
    archivePrefix = "arXiv",
    primaryClass = "astro-ph.IM",
    doi = "10.1051/0004-6361/201220873"
}

@article{Tingay:2013,
    author = "Tingay, S. J. and Goeke, R. and Bowman, J. D. and others",
    title = "{The Murchison Widefield Array: The Square Kilometre Array Precursor at Low Radio Frequencies}",
    journal = "Publ. Astron. Soc. Aust.",
    volume = "30",
    pages = "e007",
    year = "2013",
    eprint = "1206.6945",
    archivePrefix = "arXiv",
    primaryClass = "astro-ph.IM",
    doi = "10.1017/pasa.2012.007"
}

@article{Dewdney:2009,
    author = "Dewdney, P. E. and Hall, P. J. and Schilizzi, R. T. and Lazio, T. J. L. W.",
    title = "{The Square Kilometre Array}",
    journal = "Proc. IEEE",
    volume = "97",
    number = "8",
    pages = "1482--1496",
    year = "2009",
    doi = "10.1109/JPROC.2009.2021005"
}

@article{Kadota:2023kch,
    author = "Kadota, Kenji and Villanueva-Domingo, Pablo and Ichiki, Kiyotomo and Hasegawa, Kenji and Naruse, Genki",
    title = "{Boosting the 21 cm forest signals by the clumpy substructures}",
    journal = "J. Cosmol. Astropart. Phys.",
    volume = "2023",
    number = "03",
    pages = "017",
    year = "2023",
    eprint = "2209.01305",
    archivePrefix = "arXiv",
    primaryClass = "astro-ph.CO",
    doi = "10.1088/1475-7516/2023/03/017"
}

@article{Shimabukuro:2014sd,
    author = "Shimabukuro, Hayato and Ichiki, Kiyotomo and Inoue, Susumu and Yokoyama, Shuichiro",
    title = "{Probing small-scale cosmological fluctuations with the 21 cm forest: effects of neutrino mass, running spectral index and warm dark matter}",
    journal = "Phys. Rev. D",
    volume = "90",
    number = "8",
    pages = "083003",
    year = "2014",
    eprint = "1403.1605",
    archivePrefix = "arXiv",
    primaryClass = "astro-ph.CO",
    doi = "10.1103/PhysRevD.90.083003"
}

@article{Gariazzo:2019xhx,
    author = "Gariazzo, S.",
    title = "{Constraining power of open likelihoods, made prior-independent}",
    eprint = "1910.06646",
    archivePrefix = "arXiv",
    primaryClass = "astro-ph.CO",
    doi = "10.1140/epjc/s10052-020-8126-0",
    journal = "Eur. Phys. J. C",
    volume = "80",
    number = "6",
    pages = "552",
    year = "2020"
}

@article{Wouthuysen:1952,
    author  = "Wouthuysen, S. A.",
    title   = "{On the excitation mechanism of the 21-cm (radio-frequency) interstellar hydrogen emission line}",
    journal = "Astron. J.",
    volume  = "57",
    pages   = "31--32",
    year    = "1952",
    doi     = "10.1086/106661"
}

@article{Field:1958,
    author  = "Field, George B.",
    title   = "{Excitation of the Hydrogen 21-CM Line}",
    journal = "Proc. IRE",
    volume  = "46",
    pages   = "240--250",
    year    = "1958",
    doi     = "10.1109/JRPROC.1958.286741"
}

@article{WMAP:2010qai,
    author = "Komatsu, E. and others",
    collaboration = "WMAP",
    title = "{Seven-Year Wilkinson Microwave Anisotropy Probe (WMAP) Observations: Cosmological Interpretation}",
    eprint = "1001.4538",
    archivePrefix = "arXiv",
    primaryClass = "astro-ph.CO",
    doi = "10.1088/0067-0049/192/2/18",
    journal = "Astrophys. J. Suppl.",
    volume = "192",
    pages = "18",
    year = "2011"
}

@article{Furlanetto:2006jb,
    author = "Furlanetto, Steven and Oh, S. Peng and Briggs, Frank",
    title = "{Cosmology at Low Frequencies: The 21 cm Transition and the High-Redshift Universe}",
    eprint = "astro-ph/0608032",
    archivePrefix = "arXiv",
    doi = "10.1016/j.physrep.2006.08.002",
    journal = "Phys. Rept.",
    volume = "433",
    pages = "181--301",
    year = "2006"
}

@article{Hahn:2011uy,
    author = "Hahn, Oliver and Abel, Tom",
    title = "{Multi-scale initial conditions for cosmological simulations}",
    eprint = "1103.6031",
    archivePrefix = "arXiv",
    primaryClass = "astro-ph.CO",
    reportNumber = "SLAC-PUB-14463",
    doi = "10.1111/j.1365-2966.2011.18820.x",
    journal = "Mon. Not. Roy. Astron. Soc.",
    volume = "415",
    pages = "2101--2121",
    year = "2011"
}

@article{Dehnen:2012kq,
    author = "Dehnen, Walter and Aly, Hossam",
    title = "{Improving convergence in smoothed particle hydrodynamics simulations without pairing instability}",
    eprint = "1204.2471",
    archivePrefix = "arXiv",
    primaryClass = "astro-ph.IM",
    doi = "10.1111/j.1365-2966.2012.21439.x",
    journal = "Mon. Not. Roy. Astron. Soc.",
    volume = "425",
    pages = "1068",
    year = "2012"
}

@article{Welch:1967oth,
    author = "Welch, P.",
    title = "{The use of fast Fourier transform for the estimation of power spectra: A method based on time averaging over short, modified periodograms}",
    doi = "10.1109/TAU.1967.1161901",
    journal = "IEEE Trans. Audio Electroacoust.",
    volume = "15",
    number = "2",
    pages = "70--73",
    year = "1967"
}

@article{Sheth:1999mn,
    author = "Sheth, Ravi K. and Tormen, Giuseppe",
    title = "{Large scale bias and the peak background split}",
    eprint = "astro-ph/9901122",
    archivePrefix = "arXiv",
    doi = "10.1046/j.1365-8711.1999.02692.x",
    journal = "Mon. Not. Roy. Astron. Soc.",
    volume = "308",
    pages = "119",
    year = "1999"
}

@article{Salvadori:2008ju,
    author = "Salvadori, Stefania and Ferrara, Andrea",
    title = "{Ultra faint dwarfs: probing early cosmic star formation}",
    eprint = "0812.3151",
    archivePrefix = "arXiv",
    primaryClass = "astro-ph",
    doi = "10.1111/j.1745-3933.2009.00627.x",
    journal = "Mon. Not. Roy. Astron. Soc.",
    volume = "395",
    pages = "L6--L10",
    year = "2009"
}

@article{Shull_1985, title={X-ray secondary heating and ionization in quasar emission-line clouds}, volume={298}, ISSN={1538-4357}, url={http://dx.doi.org/10.1086/163605}, DOI={10.1086/163605}, journal={The Astrophysical Journal}, publisher={American Astronomical Society}, author={Shull, J. M. and van Steenberg, M. E.}, year={1985}, month=Nov, pages={268} }

@ARTICLE{2010MNRAS.404.1281P,
       author = {{Peeples}, Molly S. and {Weinberg}, David H. and {Dav{\'e}}, Romeel and {Fardal}, Mark A. and {Katz}, Neal},
        title = "{Pressure support versus thermal broadening in the Lyman {\ensuremath{\alpha}} forest - I. Effects of the equation of state on longitudinal structure}",
      journal = "Mon. Not. Roy. Astron. Soc.",
         year = 2010,
        month = may,
       volume = {404},
       number = {3},
        pages = {1281-1294},
          doi = {10.1111/j.1365-2966.2010.16383.x},
archivePrefix = {arXiv},
       eprint = {0910.0256},
 primaryClass = {astro-ph.CO},
       adsurl = {https://ui.adsabs.harvard.edu/abs/2010MNRAS.404.1281P}
}

@ARTICLE{2014MNRAS.443.1173H,
       author = {{Hu}, Chia-Yu and {Naab}, Thorsten and {Walch}, Stefanie and {Moster}, Benjamin P. and {Oser}, Ludwig},
        title = "{SPHGal: smoothed particle hydrodynamics with improved accuracy for galaxy simulations}",
      journal = "Mon. Not. Roy. Astron. Soc.",
         year = 2014,
        month = sep,
       volume = {443},
       number = {2},
        pages = {1173-1191},
          doi = {10.1093/mnras/stu1187},
archivePrefix = {arXiv},
       eprint = {1402.1788},
 primaryClass = {astro-ph.CO},
       adsurl = {https://ui.adsabs.harvard.edu/abs/2014MNRAS.443.1173H}
}

@article{Dhandha:2025dtn,
    author = "Dhandha, Jiten and Fialkov, Anastasia and Gessey-Jones, Thomas and Bevins, Harry T. J. and Tacchella, Sandro and Pochinda, Simon and Acedo, Eloy de Lera and Singh, Saurabh and Barkana, Rennan",
    title = "{Narrowing the discovery space of the cosmological 21-cm signal using multi-wavelength constraints}",
    eprint = "2508.13761",
    archivePrefix = "arXiv",
    primaryClass = "astro-ph.CO",
    doi = "10.1093/mnras/staf1736",
    journal = "Mon. Not. Roy. Astron. Soc.",
    volume = "544",
    number = "2",
    pages = "1608--1626",
    year = "2025"
}

@article{Nunhokee:2025jbn,
    author = "Nunhokee, C. D. and others",
    title = "{Limits on the 21 cm Power Spectrum at z = 6.5{\textendash}7.0 from Murchison Widefield Array Observations}",
    eprint = "2505.09097",
    archivePrefix = "arXiv",
    primaryClass = "astro-ph.CO",
    doi = "10.3847/1538-4357/adda45",
    journal = "Astrophys. J.",
    volume = "989",
    number = "1",
    pages = "57",
    year = "2025",
    note = "[Erratum: Astrophys.J. 1011, 151 (2026)]"
}

@article{HERA:2022wmy,
    author = "Abdurashidova, Zara and others",
    collaboration = "HERA",
    title = "{Improved Constraints on the 21 cm EoR Power Spectrum and the X-Ray Heating of the IGM with HERA Phase I Observations}",
    eprint = "2210.04912",
    archivePrefix = "arXiv",
    primaryClass = "astro-ph.CO",
    doi = "10.3847/1538-4357/acaf50",
    journal = "Astrophys. J.",
    volume = "945",
    number = "2",
    pages = "124",
    year = "2023"
}

@article{McGreer:2014qwa,
    author = "McGreer, Ian and Mesinger, Andrei and D'Odorico, Valentina",
    title = "{Model-independent evidence in favour of an end to reionization by $z \approx$ 6}",
    eprint = "1411.5375",
    archivePrefix = "arXiv",
    primaryClass = "astro-ph.CO",
    doi = "10.1093/mnras/stu2449",
    journal = "Mon. Not. Roy. Astron. Soc.",
    volume = "447",
    number = "1",
    pages = "499--505",
    year = "2015"
}

@article{Qin:2024cna,
    author = "Qin, Yuxiang and others",
    title = "{Percent-level timing of reionisation: Self-consistent, implicit-likelihood inference from XQR-30+ Ly{\ensuremath{\alpha}} forest data}",
    eprint = "2412.00799",
    archivePrefix = "arXiv",
    primaryClass = "astro-ph.CO",
    doi = "10.1017/pasa.2025.35",
    journal = "Publ. Astron. Soc. Austral.",
    volume = "42",
    pages = "e049",
    year = "2025"
}

@article{Ghara:2025xzu,
    author = "Ghara, R. and others",
    title = "{Constraints on the state of the intergalactic medium at z{\ensuremath{\sim}}8 {\ensuremath{-}} 10 using redshifted 21 cm observations with LOFAR}",
    eprint = "2505.00373",
    archivePrefix = "arXiv",
    primaryClass = "astro-ph.CO",
    doi = "10.1051/0004-6361/202554163",
    journal = "Astron. Astrophys.",
    volume = "699",
    pages = "A109",
    year = "2025"
}

@article{Mertens:2025pvk,
    author = "Mertens, F. G. and others",
    title = "{Deeper multi-redshift upper limits on the epoch of reionisation 21 cm signal power spectrum from LOFAR between z = 8.3 and z = 10.1}",
    eprint = "2503.05576",
    archivePrefix = "arXiv",
    primaryClass = "astro-ph.CO",
    doi = "10.1051/0004-6361/202554158",
    journal = "Astron. Astrophys.",
    volume = "698",
    pages = "A186",
    year = "2025"
}

@ARTICLE{1996ApJS..105...19K,
       author = {{Katz}, Neal and {Weinberg}, David H. and {Hernquist}, Lars},
        title = "{Cosmological Simulations with TreeSPH}",
      journal = {ApJs},
         year = 1996,
        month = jul,
       volume = {105},
        pages = {19},
          doi = {10.1086/192305},
archivePrefix = {arXiv},
       eprint = {astro-ph/9509107},
 primaryClass = {astro-ph},
       adsurl = {https://ui.adsabs.harvard.edu/abs/1996ApJS..105...19K}
}

@ARTICLE{Gnedin:2022eza,
       author = {{Gnedin}, Nickolay Y. and {Madau}, Piero},
        title = "{Modeling cosmic reionization}",
      journal = {Living Reviews in Computational Astrophysics},
         year = 2022,
        month = dec,
       volume = {8},
       number = {1},
          eid = {3},
        pages = {3},
          doi = {10.1007/s41115-022-00015-5},
archivePrefix = {arXiv},
       eprint = {2208.02260},
 primaryClass = {astro-ph.CO},
       adsurl = {https://scixplorer.org/abs/2022LRCA....8....3G}
}

@article{Mirocha:2014faa,
    author = "Mirocha, Jordan",
    title = "{Decoding the X-ray Properties of Pre-Reionization Era Sources}",
    eprint = "1406.4120",
    archivePrefix = "arXiv",
    primaryClass = "astro-ph.GA",
    doi = "10.1093/mnras/stu1193",
    journal = "Mon. Not. Roy. Astron. Soc.",
    volume = "443",
    number = "2",
    pages = "1211--1223",
    year = "2014"
}

@article{Mesinger:2010ne,
    author = "Mesinger, Andrei and Furlanetto, Steven and Cen, Renyue",
    title = "{21cmFAST: A Fast, Semi-Numerical Simulation of the High-Redshift 21-cm Signal}",
    eprint = "1003.3878",
    archivePrefix = "arXiv",
    primaryClass = "astro-ph.CO",
    doi = "10.1111/j.1365-2966.2010.17731.x",
    journal = "Mon. Not. Roy. Astron. Soc.",
    volume = "411",
    pages = "955",
    year = "2011"
}

@article{Planck:2018vyg,
    author = "Aghanim, N. and others",
    collaboration = "Planck",
    title = "{Planck 2018 results. VI. Cosmological parameters}",
    eprint = "1807.06209",
    archivePrefix = "arXiv",
    primaryClass = "astro-ph.CO",
    doi = "10.1051/0004-6361/201833910",
    journal = "Astron. Astrophys.",
    volume = "641",
    pages = "A6",
    year = "2020",
    note = "[Erratum: Astron.Astrophys. 652, C4 (2021)]"
}

@ARTICLE{2018ApJ...861L..14B,
       author = {{Ba{\~n}ados}, Eduardo and {Carilli}, Chris and {Walter}, Fabian and {Momjian}, Emmanuel and {Decarli}, Roberto and {Farina}, Emanuele P. and {Mazzucchelli}, Chiara and {Venemans}, Bram P.},
        title = "{A Powerful Radio-loud Quasar at the End of Cosmic Reionization}",
      journal = "The Astrophysical Journal Letters",
         year = 2018,
        month = jul,
       volume = {861},
       number = {2},
          eid = {L14},
        pages = {L14},
          doi = {10.3847/2041-8213/aac511},
archivePrefix = {arXiv},
       eprint = {1807.02531},
 primaryClass = {astro-ph.GA},
       adsurl = {https://scixplorer.org/abs/2018ApJ...861L..14B}
}

@ARTICLE{2025ApJ...985...34R,
       author = {{Rojas-Ruiz}, Sof{\'\i}a and {Momjian}, Emmanuel and {Davies}, Frederick B. and {Ba{\~n}ados}, Eduardo and {Eilers}, Anna-Christina and {Bosman}, Sarah B. and {Vaidya}, Bhargav and {Carilli}, Chris and {Mazzucchelli}, Chiara and {Connor}, Thomas and et al.},
        title = "{First Measurements of Black Hole Accretion and Radio-jet Timescales in a Young Quasar at the Edge of Reionization}",
      journal = "The Astrophysical Journal",
         year = 2025,
        month = may,
       volume = {985},
       number = {1},
          eid = {34},
        pages = {34},
          doi = {10.3847/1538-4357/adc4df},
archivePrefix = {arXiv},
       eprint = {2503.16609},
 primaryClass = {astro-ph.GA},
       adsurl = {https://scixplorer.org/abs/2025ApJ...985...34R}
}

@ARTICLE{2021MNRAS.502.3855L,
       author = {{Laloux}, Brivael and {Petitjean}, Patrick},
        title = "{Towards modelling ghostly damped Ly {\ensuremath{\alpha}}s}",
      journal = "Mon. Not. Roy. Astron. Soc.",
         year = 2021,
        month = apr,
       volume = {502},
       number = {3},
        pages = {3855-3869},
          doi = {10.1093/mnras/stab173},
archivePrefix = {arXiv},
       eprint = {2101.08218},
 primaryClass = {astro-ph.GA},
       adsurl = {https://scixplorer.org/abs/2021MNRAS.502.3855L}
}

@article{Naruse:2026oxg,
    author = "Naruse, Genki and Qin, Yuxiang and Ventura, Emanuele M. and Hasegawa, Kenji and Ichiki, Kiyotomo",
    title = "{The Contribution of Low-Mass Minihalos to the 21cm Forest}",
    eprint = "2611.36870",
    archivePrefix = "arXiv",
    primaryClass = "astro-ph.CO",
    month = "11",
    year = "2026"
}

\end{document}